\documentclass[sigconf]{acmart}

\usepackage[utf8]{inputenc}
\usepackage{booktabs,multirow}

\usepackage{dsfont}
\usepackage{bbm}
\usepackage{arydshln}
\usepackage{graphicx}   % 이미지 넣을 때
\usepackage{subcaption} % 서브캡션 (추천)

\hypersetup{
    colorlinks=true,
    linkcolor=blue,
    filecolor=magenta,      
    urlcolor=cyan,
    }

\usepackage[normalem]{ulem}
\usepackage{xcolor}
\usepackage[table]{xcolor}
\usepackage{color}
\usepackage{rotating}
\usepackage{amsmath}
\usepackage{array}
\usepackage{enumitem}
\usepackage[linesnumbered,algoruled,boxed,lined]{algorithm2e}
\usepackage{kotex}
\usepackage{balance}
\usepackage[short]{optidef}
\usepackage{graphicx}
\usepackage{tcolorbox}
\usepackage{hyperref}

\newcolumntype{P}[1]{>{\centering\arraybackslash}p{#1}}
\newcolumntype{R}[1]{>{\RaggedLeft\arraybackslash}p{#1}}

\newcommand{\ie}{{\it i.e.}}
\newcommand{\eg}{{\it e.g.}}

{}

\usepackage{tabularx}
\newcolumntype{Y}{>{\centering\arraybackslash}X}
\usepackage[table]{xcolor}
\definecolor{ourrow}{HTML}{EAF2FB}
\newcommand{\ce}[1]{\cellcolor{ourrow}#1}
\newcommand{\sig}{\ensuremath{^{*}}}

\AtBeginDocument{%
  }

\copyrightyear{2027}
\acmYear{2027}
\setcopyright{cc}
\setcctype{by-nc-nd}
\acmConference[WSDM '27]{Proceedings of the Twentieth ACM International Conference on Web Search and Data Mining}{February 15--19, 2027}{Hong Kong, China}
\acmBooktitle{Proceedings of the Twentieth ACM International Conference on Web Search and Data Mining (WSDM '27), February 15--19, 2027, Hong Kong, China}
\acmDOI{10.1145/3862322.3863886}
\acmISBN{979-8-4007-3117-4/2027/02}

\title{Intent-guided Semantic Regularization for LLM-enhanced Sequential Recommendation}



\author{Hye-young Kim}
\affiliation{
  \institution{Sungkyunkwan University}
  \city{Suwon}
  \country{Republic of Korea}
  }
\email{khyaa3966@skku.edu}

\author{Seongmin Park}
\affiliation{
  \institution{Hankuk University of Foreign Studies}
  \city{Yongin}
  \country{Republic of Korea}
  }
\email{seongmin.park@hufs.ac.kr}

\author{Jongwuk Lee}\authornote{Corresponding author}
\affiliation{
  \institution{Sungkyunkwan University}
  \city{Suwon}
  \country{Republic of Korea}
  }
\email{jongwuklee@skku.edu}

\begin{document}

\begin{abstract}

Large Language Model (LLM)-enhanced Sequential Recommendation (SR) leverages rich item semantics to alleviate the long-tail problem. A prominent paradigm, \emph{LLM-as-Extractor}, initializes item embeddings in SR models with LLM-generated representations, offering both efficiency and performance gains. However, existing methods have two limitations: (i) LLM semantics gradually deteriorate during behavior-driven training, and (ii) item-level representations fail to capture higher-level \emph{user intents} shared across items and users, which can provide robust guidance under sparse interactions. To address these limitations, we propose \emph{\textbf{Int}ent-guided semantic \textbf{Reg}ularization (\textbf{IntReg})}, which leverages natural-language user intents as semantic guidance in training SR models. Specifically, IntReg first constructs a domain-specific intent pool. Each user sequence is then represented as a context-dependent mixture of intents, yielding a semantic distribution over candidate items. This distribution is kept frozen and used to regularize the collaborative prediction with sequence-adaptive strength, thereby preserving LLM semantics throughout behavior-driven SR training. Extensive experiments on four real-world datasets show that IntReg consistently outperforms existing LLM-as-Extractor models, achieving gains of up to 14.5\% in N@10 overall and up to 22.4\% in H@10 for tail items. The code is available at \url{https://github.com/HyeYoung1218/IntReg}.

\end{abstract}

\maketitle

\section{Introduction}\label{sec:introduction}

Sequential recommendation (SR)~\cite{FangGZS19Suervey, WangCW19SRsurvey} aims to predict the next item a user will interact with by modeling sequential dependencies in the user's behavioral history. Although conventional SR models~\cite{TangW18Caser, HidasiKBT15GRU4Rec, KangM18SASRec, SunLWPLOJ19BERT4Rec, HidasiK18GRU4Rec+, aaai/Shin0WP24BSARec, kdd/MaKL19HGN} have achieved notable success, they still struggle with the long-tail problem~\cite{WWZ00025LLMEmb, Liu0WLLM-ESR}. Since long-tail items have only a few interactions, it is challenging to learn meaningful collaborative filtering (CF) signals from them. 

%To alleviate this problem, 

Recent studies have incorporated large language models (LLMs) \cite{MinRSVNSAHR24} into SR, complementing sparse collaborative signals with semantic knowledge derived from textual item attributes (\eg, titles, categories, and descriptions). Existing LLM-enhanced SR models fall into two directions. (i) \emph{LLM-as-Recommender}~\cite{BaoZZWF023TALLRec, LiaoL0WYW024LLaRA, LCZZX23E4SRec, acl25GRAM} directly generates recommendations (\eg, item titles) with an LLM. While effective, it requires high training or inference costs. (ii) \emph{LLM-as-Extractor}~\cite{LLM2X, WWZ00025LLMEmb, AlphaRec, Hu0LC0025Alphafuse, HeoLKK26FCRLLM, SIGIR_ACE} leverages LLM-generated item representations as the initial item embeddings of conventional SR models. Since these representations are extracted offline, training and inference involve only the lightweight SR model itself. In this work, we thus focus on the \emph{LLM-as-Extractor} paradigm, as it makes LLM semantics available to any SR backbone at low cost.

\begin{figure}\small
    \centering
    % ----------- (a) original embedding -----------
    \begin{subfigure}[t]{0.48\columnwidth}
        \centering
        \includegraphics[width=\linewidth]{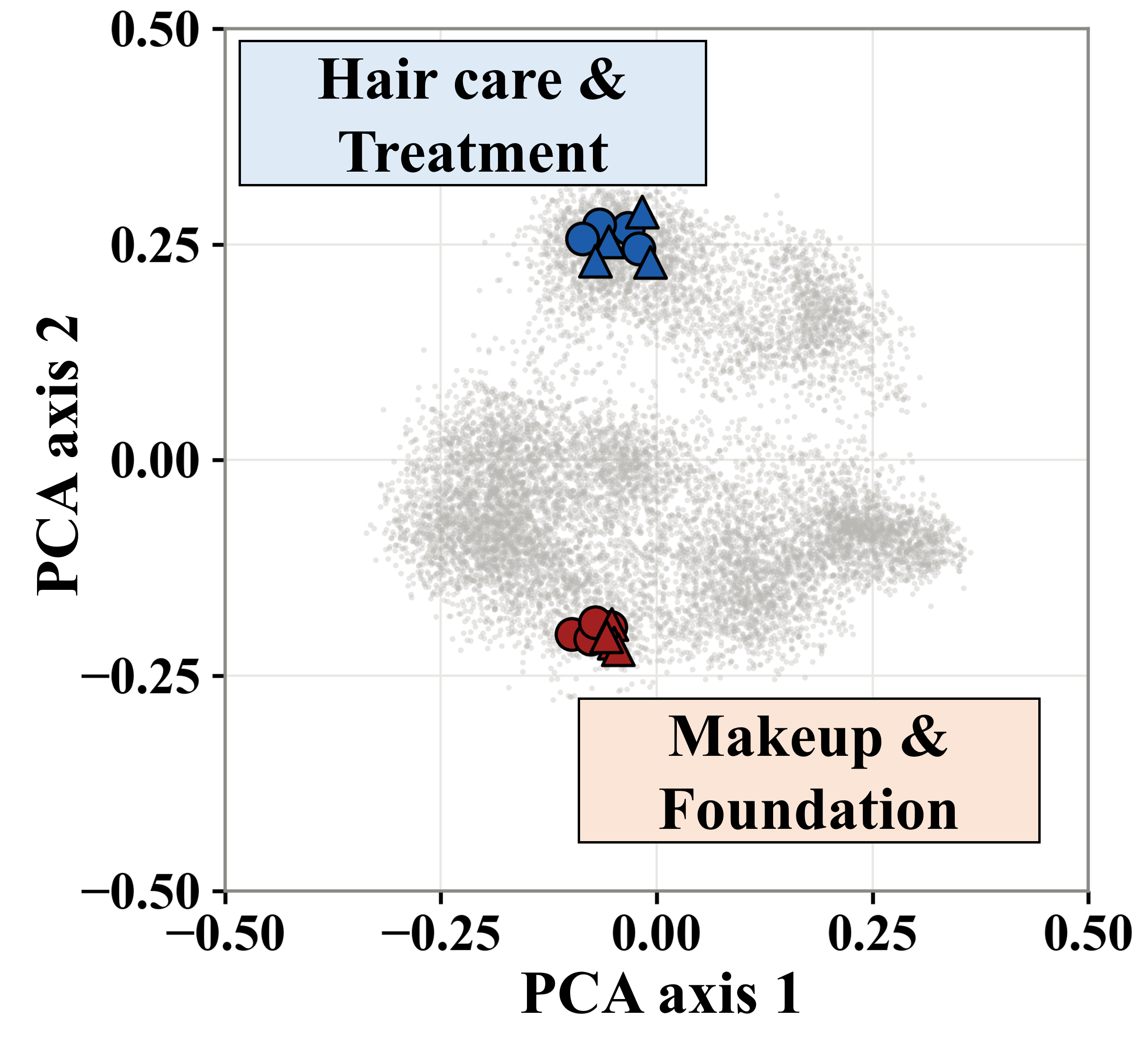}
        \caption{LLM-generated embedding}
        \label{fig:motivation_original}
    \end{subfigure}
    \hfill
    % ----------- (b) LLM2X -----------
    \begin{subfigure}[t]{0.45\columnwidth}
        \centering
        \includegraphics[width=\columnwidth]{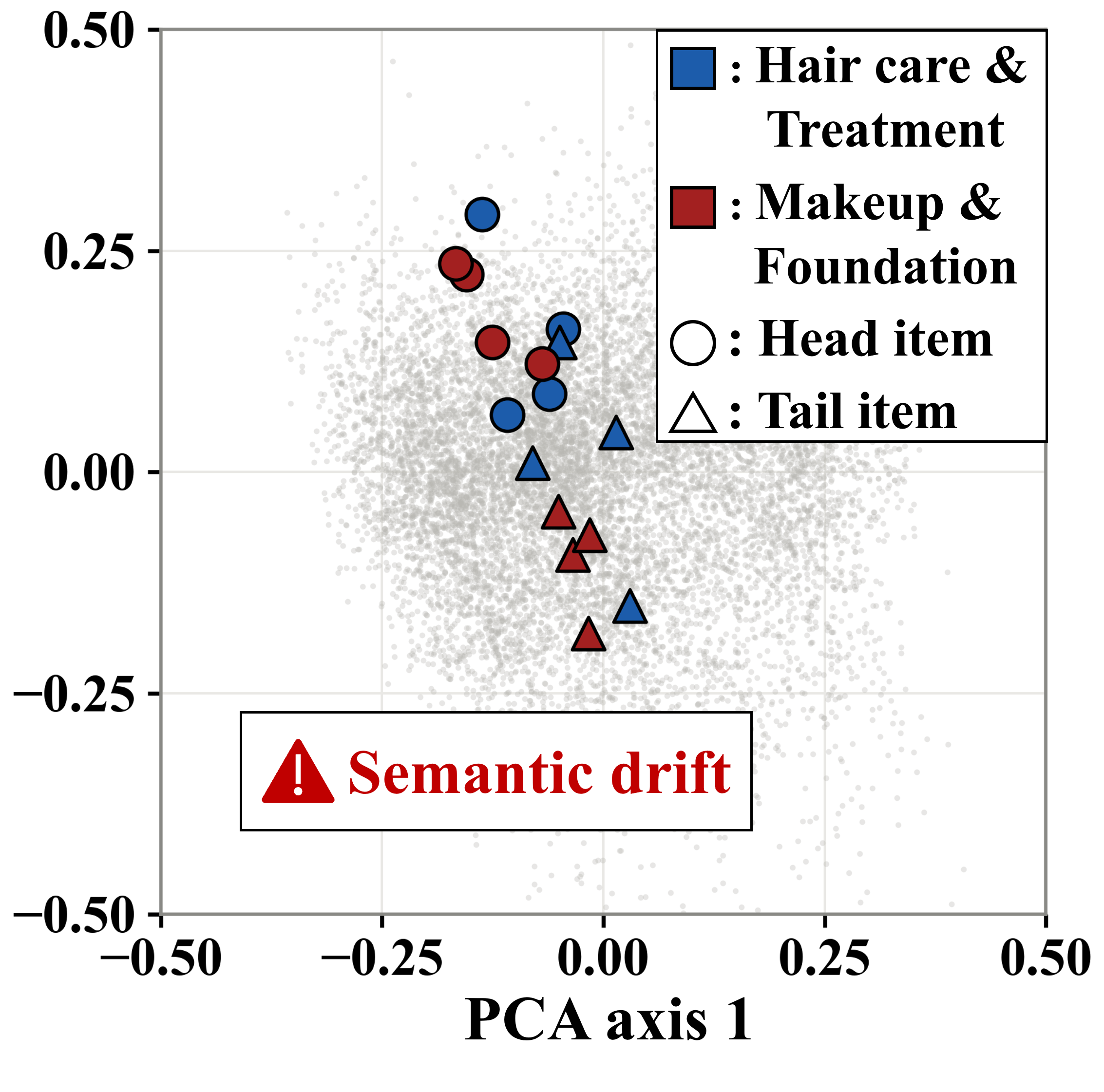}
        \caption{Trained by LLM2X}
        \label{fig:motivation_llm2x}
    \end{subfigure}
    \hfill
    \caption{
Embedding visualization of raw LLM-generated embeddings and those learned by LLM2X~\cite{LLM2X} on the Beauty dataset. Head and tail items are the top 20\% most popular and the remaining 80\% items, respectively. The embeddings learned by LLM2X drift away from the semantic relationships encoded in the original LLM space.}
    % \vspace{-4mm}
    \label{fig:motivation}
\end{figure}

% \begin{figure}\small
%     \centering
%     % ----------- (a) original embedding -----------
%     \begin{subfigure}[t]{0.345\columnwidth}
%         \centering
%         \includegraphics[width=\linewidth]{Figures/Fig1_a.png}
%         \caption{LLM embedding}
%         \label{fig:motivation_original}
%     \end{subfigure}
%     \hfill
%     % ----------- (b) LLM2X -----------
%     \begin{subfigure}[t]{0.325\columnwidth}
%         \centering
%         \includegraphics[width=\columnwidth]{Figures/Fig1_b.png}
%         \caption{LLM2X}
%         \label{fig:motivation_llm2x}
%     \end{subfigure}
%     \hfill
%     % ----------- (c) IntReg -----------
%     \begin{subfigure}[t]{0.305\columnwidth}
%         \centering
%         \includegraphics[width=\linewidth]{Figures/Fig1_c.png}
%         \caption{IntReg (Ours)}
%         \label{fig:motivation_intreg}
%     \end{subfigure}
%     % \vspace{-1mm}
%     \caption{
% Embedding visualization of raw LLM-generated embedding, LLM2X~\cite{LLM2X}, and IntReg on the Beauty dataset. Head and tail items are the top 20\% popular and the remaining 80\% items, respectively. While LLM2X~\cite{LLM2X} tends to drift away from the original LLM geometry, our method better preserves semantic relationships between items.}
%     \vspace{-4mm}
%     \label{fig:motivation}
% \end{figure}

Despite its feasibility, we observe that existing LLM-as-Extractor models exploit LLM semantics in a limited way.

\noindent
(i) \emph{LLM semantics are used only for initialization and are not preserved during training.} Regardless of how LLM embeddings are injected, subsequent training is driven solely by the recommendation objective. As a result, the initialized representations are gradually reshaped by the skewed behavioral patterns in interaction data, and the semantic structure inherited from the LLM deteriorates. In the original LLM space, items from different semantic groups form clearly separated clusters (Figure~\ref{fig:motivation_original}). However, after training, these clusters collapse into a single region, and items are arranged by behavioral patterns rather than by semantic relatedness (Figure~\ref{fig:motivation_llm2x}). This degradation is particularly harmful to tail items, which lack sufficient behavioral evidence to compensate for the loss of their initial semantic structure.

\begin{figure}[t]
\centering
\includegraphics[width=\columnwidth]{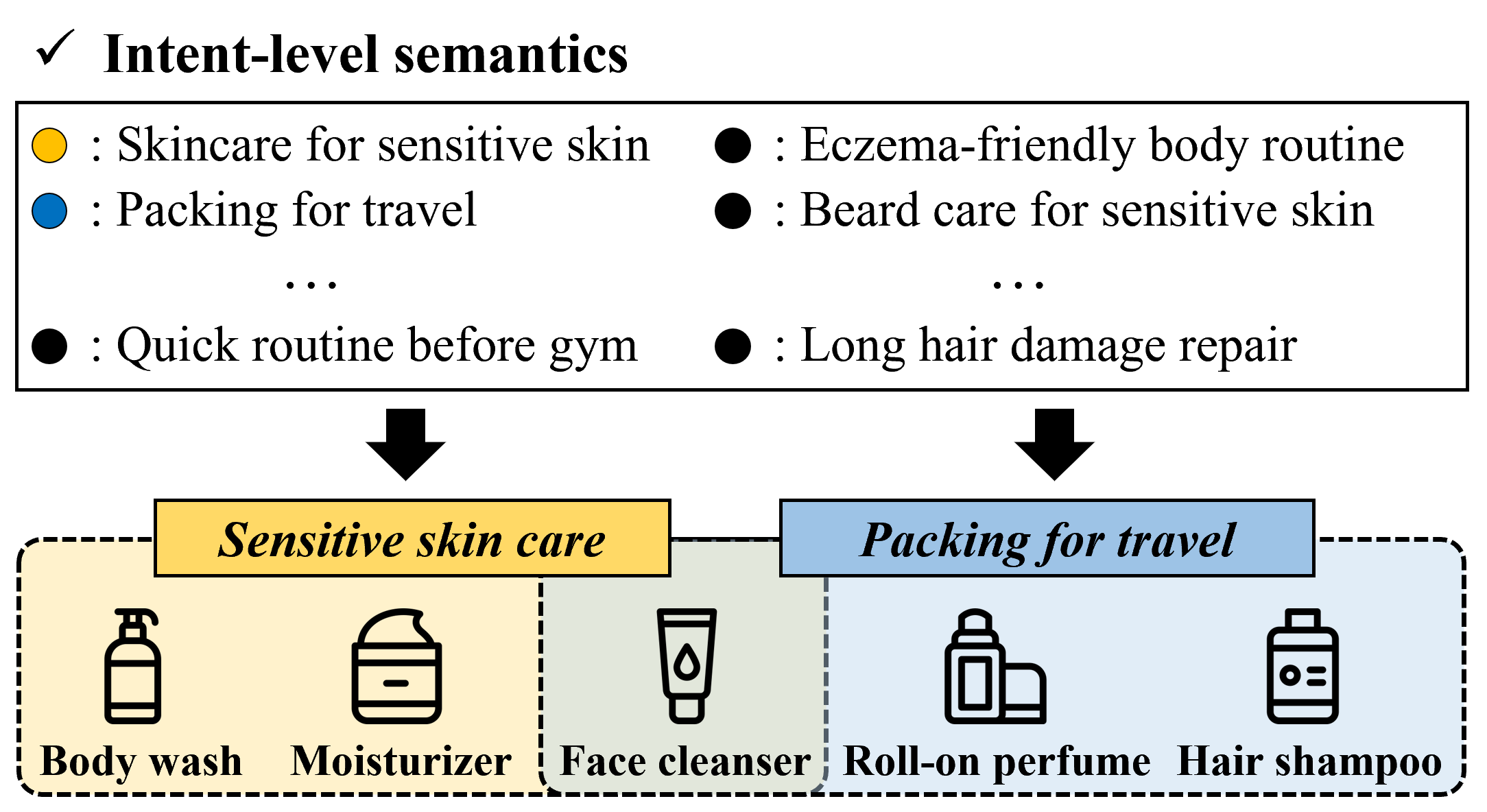}
% \vspace{-5mm}
\caption{Illustration of intent-level semantics. Natural-language user intents capture domain-specific purposes shared by items across categories, while allowing the same item to be associated with multiple intents.}
\label{fig:motivation2}
\vspace{-4mm}
\end{figure}
\noindent
(ii) \emph{LLM knowledge is used only for representing item-level semantics.} Each item is encoded independently from its own textual attributes, leaving higher-level semantic patterns shared across items implicit. Users interact with items for underlying purposes, \ie, \emph{user intents}, which often span multiple items and categories. As illustrated in Figure~\ref{fig:motivation2}, natural-language intents can express plausible user purposes within a domain, connecting items across categories that share the same intent while allowing each item to serve multiple intents. Although item-level LLM representations capture rich semantics for individual items, they fail to explicitly capture such higher-level semantic knowledge shared across items. This limitation is particularly important for tail items, whose sparse interactions provide limited evidence for learning reliable item relationships. Intent-level semantics can complement this sparse behavioral evidence by connecting items that serve similar purposes.

To address these limitations, we propose \emph{\textbf{Int}ent-guided semantic \textbf{Reg}ularization (\textbf{IntReg})}, which introduces natural-language intents as higher-level semantic guidance for collaborative learning. IntReg maintains two complementary views of each user sequence. The \emph{collaborative view} follows the conventional LLM-as-Extractor paradigm to learn sequential patterns from user interactions. In parallel, the \emph{semantic view} represents the sequence through a context-dependent mixture of intents drawn from a domain-specific intent pool, explicitly capturing higher-level semantic patterns shared across items. Operating entirely in the frozen LLM space, the semantic view provides a stable sequence-specific semantic reference that remains unaffected by behavioral optimization. IntReg then uses this reference as semantic guidance to regularize the collaborative prediction, thereby preserving LLM semantics as a persistent training signal. IntReg further adapts the regularization strength to each sequence according to the degree of disagreement between the two views.

To summarize, our main contributions are as follows:
\vspace{-1mm}
\begin{itemize}[leftmargin=4mm]
\item We identify \textbf{two key limitations} of the LLM-as-Extractor paradigm: LLM semantics progressively deteriorate during behavior-driven training, and LLM knowledge remains confined to individual items, leaving user intents shared across items unexploited.

\item We propose \textbf{IntReg}, which leverages natural-language intents to provide sequence-specific semantic guidance from frozen LLM representations and preserve LLM semantics throughout training. It further employs sequence-adaptive regularization to balance semantic and collaborative signals.

\item We conduct \textbf{extensive experiments} on four real-world datasets, demonstrating consistent gains over existing LLM-as-Extractor methods, with improvements of up to 14.5\% in N@10 overall and 22.4\% in H@10 for tail items.
\end{itemize}

\begin{figure*}[t]
\centering
\includegraphics[width=0.95\linewidth]{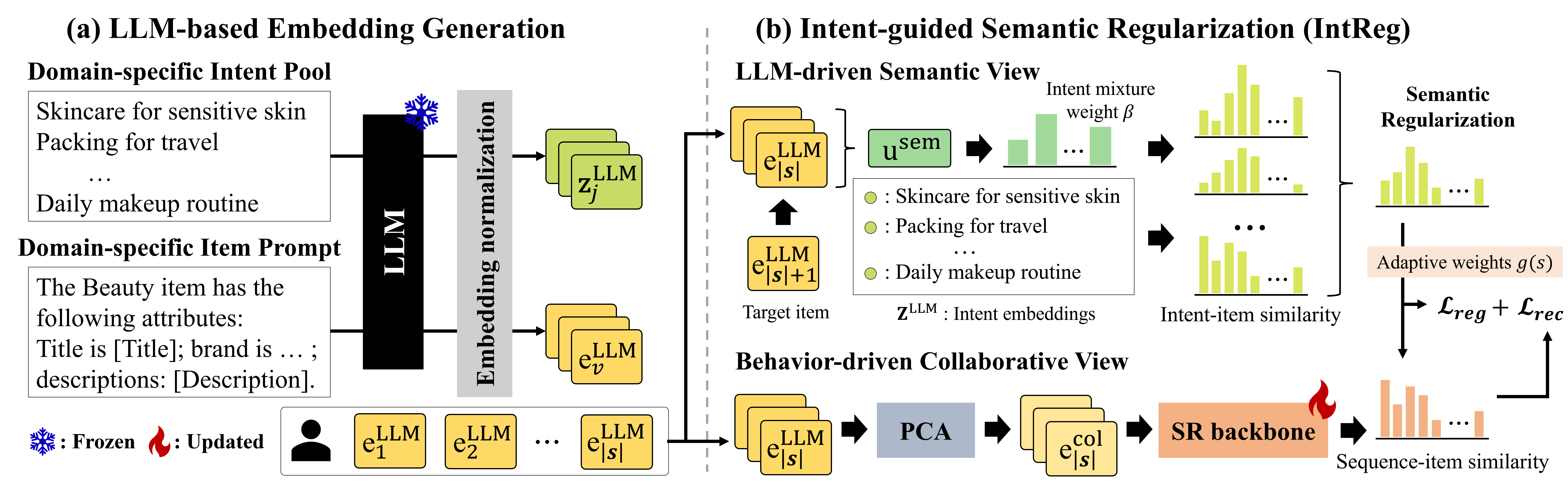}
\caption{Overall architecture of IntReg. It generates LLM-based embeddings for both items and domain-specific intents, and incorporates them into SR backbones. During training, it represents each sequence as a mixture of intents to form a semantic guidance distribution, and aligns the behavior-driven collaborative prediction with it through adaptive semantic regularization.}\label{fig:model}
\vspace{-3mm}
\end{figure*}

\section{Related Work}
\subsection{Sequential Recommendation (SR)}
Sequential recommendation (SR) aims to predict a user's next interaction based on their historical interaction sequences~\cite{TangW18Caser, KangM18SASRec, SunLWPLOJ19BERT4Rec, HidasiKBT15GRU4Rec, HidasiK18GRU4Rec+, LiZL0WG22MLP4Rec, LiZZW0WG23AutoMLP}. Numerous SR models have been proposed, including CNN-based~\cite{TangW18Caser}, RNN-based~\cite{HidasiKBT15GRU4Rec, HidasiK18GRU4Rec+}, transformer-based~\cite{KangM18SASRec, SunLWPLOJ19BERT4Rec}, and MLP-based architectures~\cite{LiZL0WG22MLP4Rec, LiZZW0WG23AutoMLP}. Beyond modeling a sequence with a single representation, multi-interest approaches~\cite{LiLWXZHKCLL19MIND, ChenZZXX21ComiRec, ZhangYYLFZC022Re4} capture multiple latent interests underlying user behavior, but induce these interests purely from behavioral co-occurrence. Some studies have explored the incorporation of item attributes by converting them into categorical IDs and integrating them with item representations~\cite{XieZK22DIFSR,Lin24MSSR,Kim00BL25Diff}. However, they have not fully exploited the rich textual information that directly conveys item semantics.

\subsection{LLM-enhanced Sequential Recommendation}
Recent advances in LLMs offer a new opportunity to directly leverage such textual semantics for SR~\cite{ZhaoFLLMWWWZTL24, WuZQWGSQZZLXC24, LDXLCLZGYTZ23, WWZ00025LLMEmb, li2023large}. Existing LLM-enhanced SR approaches fall into two paradigms, depending on whether the LLM is involved during inference.

\noindent
\textbf{LLM-as-Recommender}~\cite{BaoZZWF023TALLRec, LiaoL0WYW024LLaRA, LCZZX23E4SRec, KimKC0YP24A-LLMRec, RajputMSKVHHT0S23TIGER, Tan24IDGenRec, cikm24LETTER, ZhengHLCZCW24LCRec, acl25GRAM}. It employs LLMs for recommendation via prompt engineering and parameter-efficient fine-tuning (\eg, LoRA~\cite{HuSWALWWC22LoRA}). Representative methods such as TALLRec~\cite{BaoZZWF023TALLRec}, LLaRA~\cite{LiaoL0WYW024LLaRA}, E4SRec~\cite{LCZZX23E4SRec}, and A-LLMRec~\cite{KimKC0YP24A-LLMRec} leverage LLMs' semantic capabilities to model user preferences. More recently, generative recommendation frameworks~\cite{RajputMSKVHHT0S23TIGER, Tan24IDGenRec, cikm24LETTER, ZhengHLCZCW24LCRec, acl25GRAM} have emerged that directly generate item IDs in an autoregressive manner, but they incur non-negligible computational overhead.

\noindent
\textbf{LLM-as-Extractor}~\cite{RenWXSCWY024RLMRec, LLM2X, ZYYZLXMY25LLMInit, HuXZFWHLTZ24SAID, LXLZZFCM24TSLRec, Liu0WLLM-ESR, WWZ00025LLMEmb, AlphaRec, Hu0LC0025Alphafuse, HeoLKK26FCRLLM, SIGIR_ACE}. It leverages LLM-generated embeddings to semantically enrich SR models without incurring LLM inference costs at runtime. Direct methods such as LLM2X~\cite{LLM2X} and LLMInit~\cite{ZYYZLXMY25LLMInit} initialize item embeddings from LLM representations without further adaptation. Adapter-based methods instead learn to align LLM embeddings with the recommendation task: SAID~\cite{HuXZFWHLTZ24SAID} and TSLRec~\cite{LXLZZFCM24TSLRec} fine-tune LLMs with task-specific adapters, while LLM-ESR~\cite{Liu0WLLM-ESR}, LLMEmb~\cite{WWZ00025LLMEmb}, and AlphaRec~\cite{AlphaRec} train adapters that map LLM embeddings into behavior-aligned spaces. FCRLLM~\cite{HeoLKK26FCRLLM} combines the two, pairing direct initialization with adapter training for long-tail recommendation. Beyond these, AlphaFuse~\cite{Hu0LC0025Alphafuse} decomposes the language embeddings via singular value decomposition (SVD) and learns ID embeddings within the semantic-sparse subspace, while ACE~\cite{SIGIR_ACE} controls the anisotropy of LLM embeddings to make them better suited to SR training. 
While efficient, these approaches use LLM semantics primarily for initialization, making the inherited semantic structure susceptible to behavioral reshaping. Moreover, they exploit semantic knowledge only at the individual item-level, leaving shared higher-level patterns implicit.

To resolve this, we introduce IntReg, which uses frozen LLM-derived semantics as persistent training guidance and explicitly captures shared semantics through natural-language intents.

\section{Preliminaries}\label{sec:preliminary}

\noindent
\textbf{Problem Definition}.
Let $\mathcal{S}$ and $\mathcal{V}$ denote the sets of sequences and items, respectively. An arbitrary sequence is represented as $s = [v_1, v_2, \dots, v_{\lvert s \rvert}] \in \mathcal{S}$, where $v_k$ denotes the $k$-th interacted item and $|s|$ is the number of items interacted with by the user. Each item $v \in \mathcal{V}$ consists of a set of textual attributes $\mathcal{A}_v = \{ a_{1},\dots, a_{n} \}$, such as a title, category, brand, and description, where $n$ denotes the number of attributes for items. Given a user sequence $s$, the goal of SR is to maximize the probability of predicting the next item $v_{|s|+1}$ that the user is most likely to interact with.

\noindent
\textbf{LLM-as-Extractor Framework}. It enhances the general SR framework by replacing randomly initialized item embeddings with semantically enriched representations derived from LLMs. For each item, an LLM embedding $\mathbf{e}^{\text{LLM}} \in \mathbb{R}^{d^{\text{LLM}}}$ is obtained from its textual attributes (\eg, $d^{\text{LLM}}=3072$ for \textit{text-embedding-3-large}\footnote{\url{https://platform.openai.com/docs/guides/embeddings}}). Since SR models typically operate in much lower dimensions (\eg, $d=256$), LLM-derived item embeddings are transformed into $\mathbf{e} \in \mathbb{R}^d$ using various transformation methods~\cite{LLM2X, Liu0WLLM-ESR, WWZ00025LLMEmb, AlphaRec, Hu0LC0025Alphafuse}. The resulting embeddings are then fed into the sequence encoder $f_{\text{SR}}(\cdot)$ in the same manner as in the conventional SR framework, enabling LLM semantics to be incorporated without modifying the SR backbone.

\begin{figure}[t]
\centering
\includegraphics[width=\columnwidth]{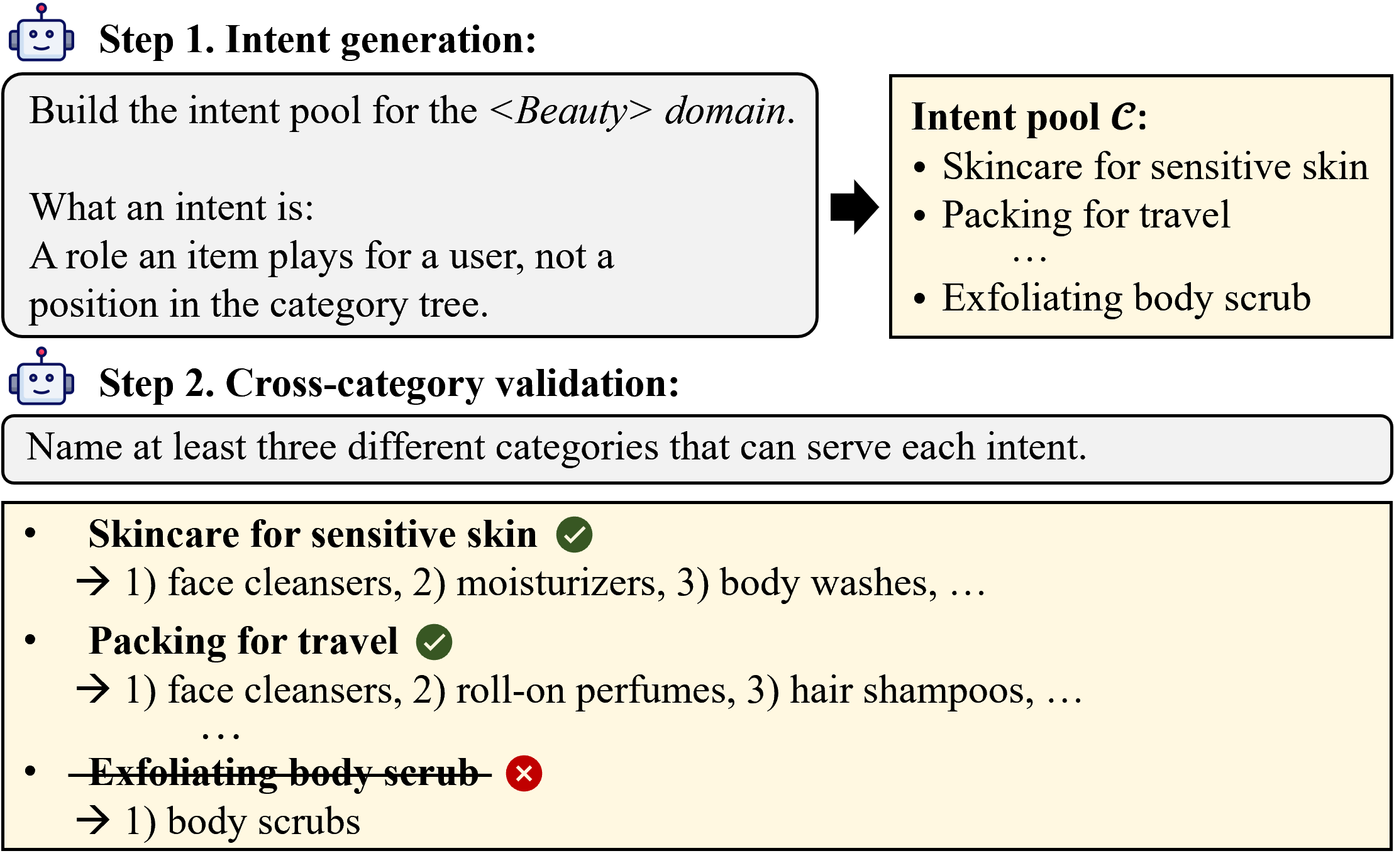}
\vspace{-5mm}
\caption{Example of domain-specific intent pool generation.}
\label{fig:intent_gen}
\vspace{-4mm}
\end{figure}

\section{Proposed Method: IntReg}\label{sec:model}
In this section, we propose \emph{\textbf{Int}ent-guided semantic \textbf{Reg}ularization (\textbf{IntReg})}, which derives sequence-specific semantic guidance from natural-language intents. Figure~\ref{fig:model} illustrates the overall framework. It first constructs a domain-specific pool of natural-language intents (Section~\ref{sec:intent_pool}), then maps the intents and textual item attributes into normalized embeddings in a shared semantic space (Section~\ref{sec:embedding_generation}). Based on these embeddings, IntReg maintains two complementary views of each user sequence. The \textit{behavior-driven collaborative view} captures fine-grained item preferences from observed interactions using an SR backbone (Section~\ref{sec:collaborative_view}), while the \textit{LLM-driven semantic view} captures higher-level semantic patterns shared across items by representing each sequence as a context-dependent mixture of intents (Section~\ref{sec:semantic_view}). During training, IntReg regularizes the collaborative view using the semantic view, adaptively adjusting the strength of semantic guidance for each sequence (Section~\ref{sec:semantic_regularization}).

\subsection{Domain-specific Intent Pool Generation}\label{sec:intent_pool}
To capture higher-level semantics shared across items, IntReg constructs a domain-specific pool of natural-language intents. As illustrated in Figure~\ref{fig:intent_gen}, the pool is generated from the LLM's domain knowledge and validated to ensure that each intent captures a purpose shared across different item categories.

\vspace{1mm}
\noindent
\textbf{Intent Generation}.
An intent describes an underlying purpose that multiple items can serve, rather than a taxonomic category tied to individual items. Given only the domain name, we prompt an LLM (\textit{gpt-5-2025-08-07}\footnote{\url{https://openai.com/index/introducing-gpt-5}}) to generate an intent pool $\mathcal{C}=\{c_1,\dots,c_M\}$, where $M \ll |\mathcal{V}|$. Specifically, we generate 120 initial intents for each dataset. The prompt explicitly defines the role of intent and excludes phrases that merely restate item attributes.

\vspace{1mm}
\noindent
\textbf{Cross-category Validation}.
A valid intent should capture a higher-level purpose shared across items rather than describe a particular type of item. To verify this property, we require the LLM to identify at least three distinct categories whose items can fulfill each generated intent, and discard those that fail this criterion. In Figure~\ref{fig:intent_gen}, \textit{skincare for sensitive skin} and \textit{packing for travel} are retained because they span multiple categories, whereas \textit{exfoliating body scrub} is filtered out because it only describes a specific product type.

\subsection{LLM-based Embedding Generation} \label{sec:embedding_generation}
\noindent
\textbf{Item and Intent Encoding}.
To establish a shared semantic space between items and intents, we encode both using the same LLM.
For each item $v \in \mathcal{V}$, we construct a prompt $\mathcal{T}_v$ from its textual attributes. Specifically, for e-commerce datasets, we use the template \textit{``The <dataset name> item has the following attributes: title is <title>; brand is <brand>; category is <category>; description is <description>.''} We then obtain its LLM representation:
\begin{equation}
    \mathbf{e}^{\text{LLM}}_v
    = \operatorname{LLM}(\mathcal{T}_v)
    \in \mathbb{R}^{d^{\text{LLM}}}.
\end{equation}
For each intent $c_j \in \mathcal{C}$, we directly encode its natural-language phrase using the same embedding model:
\begin{equation}
    \mathbf{z}^{\text{LLM}}_j = \operatorname{LLM}(c_j)
    \in \mathbb{R}^{d^{\text{LLM}}}.
\end{equation}
We use \textit{text-embedding-3-large}\footnote{\url{https://platform.openai.com/docs/guides/embeddings}} as the base embedding model. We precompute all embeddings offline and store them as
$\mathbf{E}^{\text{LLM}} \in \mathbb{R}^{|\mathcal{V}| \times d^{\text{LLM}}}$ and $\mathbf{Z}^{\text{LLM}} \in \mathbb{R}^{M \times d^{\text{LLM}}}$, respectively.

\vspace{1mm}
\noindent
\textbf{Embedding Normalization}.
LLM embeddings are known to occupy an anisotropic region of the representation space~\cite{SIGIR_ACE, JiangJHZWZWHDZ22, GodeyCS24}, and their variance scale differs substantially from that of embeddings conventionally used in SR models. This scale mismatch hinders the model from incorporating semantic information in early training~\cite{plmemb}. We therefore standardize and rescale the embeddings to a target standard deviation $\sigma_{\text{tar}}$:
\begin{equation}
    \mathbf{E}^{\text{LLM}} \leftarrow \left(\mathbf{E}^{\text{LLM}} -
    \mu_{\text{LLM}}\right) \times \frac{\sigma_{\text{tar}}}{\sigma_{\text{LLM}}},
\end{equation}
where $\mu_{\text{LLM}}$ and $\sigma_{\text{LLM}}$ denote the mean and standard deviation of $\mathbf{E}^{\text{LLM}}$, respectively. We apply the same transformation, using the item embedding statistics, to $\mathbf{Z}^{\text{LLM}}$ to ensure a consistent semantic space for items and intents. All subsequent operations use these normalized embeddings.

\subsection{Behavior-driven Collaborative View}\label{sec:collaborative_view}
The collaborative view learns item-level sequential patterns from user--item interactions using a conventional SR backbone. Starting from LLM-derived item embeddings, it learns sequence representations through behavior-driven recommendation learning.

\vspace{1mm}
\noindent
\textbf{Embedding Transformation}.
Since LLM-derived embeddings typically have a much higher dimensionality than the latent space of SR backbones, we transform the normalized embeddings $\mathbf{E}^{\text{LLM}}$ into $d$-dimensional representations using PCA~\cite{LLM2X}:
\begin{equation}
    \mathbf{E}^{\text{col}}
    = \operatorname{PCA}(\mathbf{E}^{\text{LLM}}),
    \qquad \text{where} \ 
    \mathbf{E}^{\text{col}}
    \in \mathbb{R}^{|\mathcal{V}| \times d}.
\end{equation}
The transformed embeddings serve as the initial item embeddings of the SR backbone and are subsequently fine-tuned.

\vspace{1mm}
\noindent
\textbf{Collaborative Sequence Representation}.
Given a sequence of the transformed item embeddings, the SR backbone $f_{\text{SR}}(\cdot)$ constructs a collaborative sequence representation $\mathbf{u}^{\text{col}}$:
\begin{equation} \label{eq:backbone}
    \mathbf{u}^{\text{col}} = f_{\text{SR}} \left([\mathbf{e}_{1}^{\text{col}}, \mathbf{e}_{2}^{\text{col}}, \dots, \mathbf{e}_{|s|}^{\text{col}}]\right).
\end{equation}
Here, $\mathbf{u}^{\text{col}} \in \mathbb{R}^{d}$ summarizes the interaction history according to the sequential patterns learned from behavioral supervision. Following prior work~\cite{WWZ00025LLMEmb, Liu0WLLM-ESR}, we adopt three widely used SR backbones, GRU4Rec~\cite{HidasiKBT15GRU4Rec}, BERT4Rec~\cite{SunLWPLOJ19BERT4Rec}, and SASRec~\cite{KangM18SASRec}.

\vspace{1mm}
\noindent
\textbf{Collaborative Item Distribution}.
We compute the prediction distribution over all candidate items by matching $\mathbf{u}^{\text{col}}$ against the collaborative item embeddings $\mathbf{E}^{\text{col}}$:
\begin{equation} \label{eq:item_pred}
    \mathbf{P}^{\text{col}}
    =
    \operatorname{softmax}\left(
    \mathbf{u}^{\text{col}} \cdot 
    (\mathbf{E}^{\text{col}})^{\top}
    \right),
\end{equation}
where $\mathbf{P}^{\text{col}} \in \mathbb{R}^{|\mathcal{V}|}$ denotes the predicted probability distribution over candidate items. The collaborative view is optimized with the standard next-item prediction objective:
\begin{equation} \label{eq:rec_loss}
    \mathcal{L}_{\text{rec}}
    =
    -\sum_{v \in \mathcal{V}}
    \mathbf{y}_v \log \mathbf{P}^{\text{col}}_v,
\end{equation}
where $\mathbf{y} \in \{0,1\}^{|\mathcal{V}|}$ is the one-hot vector indicating the target item.

This view learns fine-grained distinctions among items directly from observed interactions. However, when used alone with Eq.~\eqref{eq:rec_loss}, behavior-driven optimization can progressively overwrite the semantic structure inherited from the LLM. We therefore complement the collaborative view with a semantic view that is independent of behavioral optimization and organizes LLM semantics through intents shared across items.

\subsection{LLM-driven Semantic View} \label{sec:semantic_view}
The semantic view provides a stable reference for the collaborative view using the frozen LLM space. Rather than relying on individual item-level semantics, it organizes items through the higher-level intents they share and adapts this semantic structure to each sequence. Specifically, it identifies a context-dependent mixture of intents to construct a sequence-specific semantic reference that remains independent of behavioral optimization.

\vspace{1mm}
\noindent
\textbf{Intent-conditioned Item Distribution}.
Each intent $c_j$ defines a distribution over candidate items according to their semantic similarity in the LLM space:
\begin{equation}\label{eq:intent_cond}
    P(v \mid c_j) = \frac{\exp\!\left(\mathbf{z}^{\text{LLM}}_{j} \cdot
    \mathbf{e}^{\text{LLM}}_{v} / \tau_{\text{int}}\right)}{\sum_{v' \in \mathcal{V}}
    \exp\!\left(\mathbf{z}^{\text{LLM}}_{j} \cdot \mathbf{e}^{\text{LLM}}_{v'} /
    \tau_{\text{int}}\right)},
\end{equation}
where $\mathbf{z}^{\text{LLM}}_{j}, \mathbf{e}^{\text{LLM}}_{v} \in \mathbb{R}^{d^{\text{LLM}}}$, and $\tau_{\text{int}}$ is a temperature controlling the sharpness of the distribution. For each intent $c_j$, $P(\cdot \mid c_j) \in \mathbb{R}^{|\mathcal{V}|}$ denotes the resulting probability distribution over all candidate items. Each intent thereby provides a higher-level semantic grouping of items that can serve a common purpose. Since the item and intent embeddings are frozen, all intent-conditioned item distributions can be precomputed before training.

\vspace{1mm}
\noindent
\textbf{Semantic Sequence Representation}.
Unlike the collaborative representation $\mathbf{u}^{\text{col}}$ learned from behavioral supervision, the semantic representation is constructed entirely in the frozen LLM space. To identify the semantics relevant to the current interaction, we use the target item as a semantic cue. As the user's eventual choice, the target helps distinguish which parts of the interaction history are most relevant to the current interaction. We therefore construct a target-aware sequence representation by weighting historical items according to their semantic similarity to the target:
\begin{equation}\label{eq:query}
    \mathbf{u}^{\text{sem}} = \sum_{k=1}^{|s|} a_k \mathbf{e}^{\text{LLM}}_{v_k},
    \quad
    a_k = \frac{\exp\!\left(\mathbf{e}^{\text{LLM}}_{v_{|s|+1}} \cdot
    \mathbf{e}^{\text{LLM}}_{v_k}\right)}{\sum_{k'=1}^{|s|}
    \exp\!\left(\mathbf{e}^{\text{LLM}}_{v_{|s|+1}} \cdot
    \mathbf{e}^{\text{LLM}}_{v_{k'}}\right)}.
\end{equation}
Here, a historical item can play different roles across sequences, as its weight depends on the target item. Since $\mathbf{u}^{\text{sem}} \in \mathbb{R}^{d^{\text{LLM}}}$ is used only to construct the training-time semantic guidance, the target item is not required at inference time.

\vspace{1mm}
\noindent
\textbf{Semantic Item Distribution}.
Given the semantic sequence representation $\mathbf{u}^{\text{sem}}$, we determine how strongly each intent is associated with the current interaction by matching $\mathbf{u}^{\text{sem}}$ against the intent embeddings. Specifically, we compute the sequence-specific intent mixture weights $\beta(s) \in \mathbb{R}^{M}$ as:
\begin{equation}\label{eq:beta}
    \beta_j(s) = \frac{\exp\!\left(\mathbf{u}^{\text{sem}} \cdot \mathbf{z}^{\text{LLM}}_{j} /
    \tau_{\text{mix}}\right)}{\sum_{j'=1}^{M} \exp\!\left(\mathbf{u}^{\text{sem}} \cdot
    \mathbf{z}^{\text{LLM}}_{j'} / \tau_{\text{mix}}\right)},
\end{equation}
where $\beta_j(s)$ denotes the relative contribution of intent $c_j$ to sequence $s$ and $\tau_{\text{mix}}$ is a temperature controlling the sharpness of the distribution. Since a sequence may reflect multiple intents, $\beta(s)$ captures their context-dependent mixture rather than assigning the sequence to a single intent. 

We then aggregate the intent-conditioned item distributions in Eq.~\eqref{eq:intent_cond} according to these mixture weights:
\begin{equation}\label{eq:teacher}
    \mathbf{P}^{\text{sem}}
    =
    \sum_{j=1}^{M}
    \beta_j(s) P(\cdot \mid c_j),
\end{equation}
where $\mathbf{P}^{\text{sem}} \in \mathbb{R}^{|\mathcal{V}|}$ denotes the resulting semantic item distribution over all candidate items. Each intent contributes candidate items associated with the purpose it represents, while $\beta(s)$ determines its contribution to the resulting distribution. Consequently, $\mathbf{P}^{\text{sem}}$ assigns higher probability to items related to the sequence through its context-dependent mixture of intents, rather than through the semantics of any individual item. 

\subsection{Adaptive Semantic Regularization}\label{sec:semantic_regularization}
We use the semantic distribution $\mathbf{P}^{\text{sem}}$ as sequence-specific guidance to regularize the collaborative prediction $\mathbf{P}^{\text{col}}$. Specifically, we minimize their KL divergence:
\begin{equation}\label{eq:kd}
    \mathcal{L}_{\text{reg}}(s) = \text{KL}\!\left(\mathbf{P}^{\text{sem}}
    \parallel \mathbf{P}^{\text{col}}\right) = \sum_{v \in \mathcal{V}}
    \mathbf{P}^{\text{sem}}_{v} \log\!\left(
    \frac{\mathbf{P}^{\text{sem}}_{v}}{\mathbf{P}^{\text{col}}_{v}}\right).
\end{equation}
Minimizing this divergence softly guides the collaborative prediction toward the intent-level semantics encoded by the LLM, without directly constraining individual item representations.

\vspace{1mm}
\noindent
\textbf{Adaptive Regularization Strength}.
The semantic distribution should not guide every sequence equally, since its agreement with the collaborative evidence can vary across sequences. Applying a fixed regularization strength may suppress useful signals when the two strongly disagree. Motivated by adaptive loss weighting~\cite{KendallGCKD, sun2026uncertainty}, we introduce a sequence-specific regularization weight $g(s)$ that determines the strength of semantic guidance for each sequence:
\begin{equation}\label{eq:gate}
    g(s) = \text{softplus}\!\left(\text{MLP}\!\left(\text{detach}
    (\mathbf{u}^{\text{col}})\right)\right) \in (0, \infty),
\end{equation}
where $g(s)$ denotes the sequence-specific regularization weight predicted from the collaborative sequence representation. The detach operation prevents gradients from $g(s)$ from propagating into the SR backbone.

The overall training objective is defined as:
\begin{equation}\label{eq:total}
    \mathcal{L} = \mathcal{L}_{\text{rec}} + \mathbb{E}_{s}\!\left[\,g(s)\,
    \mathcal{L}_{\text{reg}}(s) - \lambda \log g(s)\,\right],
\end{equation}
where $\lambda>0$ controls the scale of the regularization weights. For a fixed $\mathcal{L}_{\text{reg}}(s)$, the sequence-wise regularization term has an optimum at $g^{*}(s)=\lambda/\mathcal{L}_{\text{reg}}(s)$. This inverse relationship encourages smaller regularization weights when the semantic guidance and collaborative prediction disagree, and larger weights when they are more compatible. Meanwhile, the logarithmic term prevents the trivial solution $g(s)\rightarrow0$. Together, these terms allow the strength of semantic guidance to adapt across sequences while ensuring that semantic regularization is not simply suppressed.

\vspace{1mm}
\noindent
\textbf{Training and Inference}.
IntReg is trained with the objective in Eq.~\eqref{eq:total}, while the intent pool and all LLM-derived representations remain fixed. At inference, only the collaborative view is used to rank candidate items according to $\mathbf{P}^{\text{col}}$ in Eq.~\eqref{eq:item_pred}; the semantic view is used only as training-time supervision. IntReg therefore introduces no additional inference-time computation over the underlying SR backbone.

\section{Experimental Settings}\label{exp:setup}
\begin{table}[]\small
\caption{Data statistics after preprocessing. Avg. Length indicates the average number of interactions per user.}  \label{tab:dataset}
\vspace{-3mm}
\setlength{\tabcolsep}{4.5pt}
\begin{tabular}{c|ccccc}
\toprule
Dataset & \# Users & \# Items & \# Interactions & Avg. Length & Sparsity \\ \midrule
Beauty  & 22,363 & 12,101 & 198,502 & 8.9  & 99.93\% \\
Toys    & 19,412 & 11,924 & 167,597 & 8.6  & 99.93\% \\
Sports  & 35,598 & 18,357 & 296,337 & 8.3  & 99.95\% \\
Yelp    & 30,449 & 20,038 & 316,541 & 10.4 & 99.95\% \\
\bottomrule
\end{tabular}
\vspace{-4mm}
\end{table}

% \begin{table}[]\small
% \caption{Data statistics after preprocessing. Avg. Length indicates the average number of interactions per user.}  \label{tab:dataset}
% \vspace{-3mm}
% \begin{tabular}{c|ccccc}
% \toprule
% Dataset         & Beauty  & Toys    & Sports  & Yelp    & ML-20M      \\ \midrule
% \# Users        & 22,363  & 19,412  & 35,598  & 30,449  & 138,493     \\
% \# Items        & 12,101  & 11,924  & 18,357  & 20,038  & 18,345      \\
% \# Interactions & 198,502 & 167,597 & 296,337 & 316,541 & 19,984,024  \\
% Avg. Length     & 8.9     & 8.6     & 8.3     & 10.4    & 144.3       \\ 
% Sparsity        & 99.93\% & 99.93\% & 99.95\% & 99.95\% & 99.21\%     \\
% \bottomrule
% \end{tabular}
% \vspace{-2mm}
% \end{table}
\begin{table*}[t]\small
\renewcommand{\arraystretch}{0.92}
\setlength{\tabcolsep}{4pt}
\caption{Overall performance comparison on four datasets with three SR backbones. The best and the second-best results are in \textbf{bold} and \underline{underlined}, respectively. `*' indicates that IntReg shows a statistically significant gain over the best competitive model ($p < 0.05$ for a one-tailed paired t-test).}
\label{tab:main}
\vspace{-3mm}
\begin{tabular}{c|c|cccc|cccc|cccc}
\toprule
\multirow{2}{*}{\textbf{Dataset}} & \multirow{2}{*}{\textbf{Model}}
& \multicolumn{4}{c|}{\textbf{GRU4Rec}}
& \multicolumn{4}{c|}{\textbf{BERT4Rec}}
& \multicolumn{4}{c}{\textbf{SASRec}} \\
& & H@10 & H@20 & N@10 & N@20 & H@10 & H@20 & N@10 & N@20 & H@10 & H@20 & N@10 & N@20 \\
\midrule
\multirow{10}{*}{Beauty}
& Vanilla       & 0.0249 & 0.0390 & 0.0131 & 0.0167 & 0.0314 & 0.0484 & 0.0159 & 0.0202 & 0.0508 & 0.0725 & 0.0251 & 0.0306 \\ \cmidrule{2-14}
& LLM2X         & 0.0388 & 0.0592 & 0.0202 & 0.0253 & 0.0487 & 0.0775 & 0.0243 & 0.0314 & \underline{0.0894} & 0.1277 & 0.0421 & 0.0518 \\
& LLMEmb        & 0.0540 & 0.0815 & 0.0281 & 0.0350 & 0.0557 & \underline{0.0899} & \underline{0.0272} & \underline{0.0358} & 0.0738 & 0.1129 & 0.0355 & 0.0453 \\
& AlphaFuse     & 0.0568 & 0.0879 & 0.0289 & 0.0367 & 0.0491 & 0.0818 & 0.0243 & 0.0325 & 0.0872 & 0.1266 & 0.0420 & 0.0519 \\
& AlphaRec      & 0.0545 & 0.0859 & 0.0274 & 0.0352 & \underline{0.0567} & 0.0881 & 0.0265 & 0.0344 & 0.0826 & 0.1249 & 0.0403 & 0.0510 \\
& FCRLLM        & \underline{0.0763} & \underline{0.1141} & \underline{0.0400} & \underline{0.0494} & 0.0523 & 0.0853 & 0.0253 & 0.0335 & 0.0867 & \underline{0.1306} & 0.0410 & 0.0520 \\
& ACE           & 0.0558 & 0.0849 & 0.0289 & 0.0361 & 0.0538 & 0.0843 & 0.0265 & 0.0343 & 0.0882 & 0.1286 & \underline{0.0427} & \underline{0.0528} \\ \cmidrule{2-14}
& \ce{\textbf{IntReg (Ours)}} & \ce{\textbf{0.0783}\sig} & \ce{\textbf{0.1197}\sig} & \ce{\textbf{0.0410}} & \ce{\textbf{0.0515}\sig} & \ce{\textbf{0.0591}\sig} & \ce{\textbf{0.0969}\sig} & \ce{\textbf{0.0294}\sig} & \ce{\textbf{0.0388}\sig} & \ce{\textbf{0.0969}\sig} & \ce{\textbf{0.1380}\sig} & \ce{\textbf{0.0451}\sig} & \ce{\textbf{0.0555}\sig} \\
% & Gain (\%)     & 2.62 & 4.94 & 2.58 & 4.25 & 4.29 & 7.82 & 7.97 & 6.20 & 8.35 & 5.61 & 5.70 & 5.24 \\
\midrule
\multirow{10}{*}{Toys}
& Vanilla       & 0.0138 & 0.0217 & 0.0069 & 0.0089 & 0.0093 & 0.0146 & 0.0049 & 0.0062 & 0.0455 & 0.0597 & 0.0245 & 0.0281 \\ \cmidrule{2-14}
& LLM2X         & 0.0264 & 0.0410 & 0.0133 & 0.0169 & 0.0483 & 0.0756 & 0.0242 & 0.0311 & 0.0945 & 0.1320 & 0.0438 & 0.0526 \\
& LLMEmb        & 0.0454 & 0.0712 & 0.0228 & 0.0293 & 0.0544 & \underline{0.0872} & 0.0263 & 0.0345 & 0.0845 & 0.1214 & 0.0400 & 0.0493 \\
& AlphaFuse     & 0.0590 & 0.0879 & 0.0298 & 0.0371 & 0.0548 & 0.0863 & 0.0270 & 0.0350 & 0.0927 & 0.1312 & 0.0444 & 0.0541 \\
& AlphaRec      & 0.0490 & 0.0757 & 0.0246 & 0.0313 & \underline{0.0554} & 0.0852 & \underline{0.0275} & \underline{0.0352} & 0.0938 & 0.1367 & 0.0449 & 0.0558 \\
& FCRLLM        & \underline{0.0836} & \underline{0.1190} & \underline{0.0433} & \underline{0.0529} & \underline{0.0554} & 0.0860 & 0.0270 & 0.0351 & \underline{0.0970} & \underline{0.1403} & \underline{0.0453} & \underline{0.0563} \\
& ACE           & 0.0499 & 0.0771 & 0.0255 & 0.0323 & 0.0511 & 0.0815 & 0.0255 & 0.0331 & 0.0920 & 0.1320 & 0.0427 & 0.0528 \\ \cmidrule{2-14}
& \ce{\textbf{IntReg (Ours)}} & \ce{\textbf{0.0881}\sig} & \ce{\textbf{0.1259}\sig} & \ce{\textbf{0.0448}\sig} & \ce{\textbf{0.0544}\sig} & \ce{\textbf{0.0626}\sig} & \ce{\textbf{0.0984}\sig} & \ce{\textbf{0.0301}\sig} & \ce{\textbf{0.0391}\sig} & \ce{\textbf{0.1022}\sig} & \ce{\textbf{0.1446}\sig} & \ce{\textbf{0.0473}\sig} & \ce{\textbf{0.0580}\sig} \\
% & Gain (\%)     & 5.34 & 5.83 & 3.62 & 2.84 & 13.00 & 12.84 & 11.47 & 10.86 & 5.33 & 3.06 & 4.34 & 3.14 \\
\midrule
\multirow{10}{*}{Sports}
& Vanilla       & 0.0131 & 0.0203 & 0.0069 & 0.0088 & 0.0104 & 0.0165 & 0.0055 & 0.0070 & 0.0239 & 0.0343 & 0.0114 & 0.0140 \\ \cmidrule{2-14}
& LLM2X         & 0.0217 & 0.0335 & 0.0118 & 0.0147 & 0.0297 & 0.0479 & 0.0148 & 0.0194 & \underline{0.0544} & 0.0803 & 0.0248 & 0.0313 \\
& LLMEmb        & 0.0358 & 0.0546 & 0.0193 & 0.0240 & 0.0352 & 0.0563 & \underline{0.0178} & 0.0231 & 0.0460 & 0.0697 & 0.0233 & 0.0292 \\
& AlphaFuse     & 0.0318 & 0.0510 & 0.0161 & 0.0209 & 0.0326 & 0.0532 & 0.0163 & 0.0215 & 0.0531 & 0.0796 & 0.0246 & 0.0314 \\
& AlphaRec      & 0.0344 & 0.0542 & 0.0182 & 0.0232 & \underline{0.0359} & \underline{0.0572} & 0.0176 & \underline{0.0232} & 0.0520 & 0.0786 & \underline{0.0258} & \underline{0.0325} \\
& FCRLLM        & \underline{0.0482} & \underline{0.0719} & \underline{0.0230} & \underline{0.0293} & 0.0330 & 0.0546 & 0.0161 & 0.0216 & 0.0525 & 0.0802 & 0.0244 & 0.0314 \\
& ACE           & 0.0367 & 0.0558 & 0.0190 & 0.0238 & 0.0326 & 0.0524 & 0.0164 & 0.0214 & 0.0526 & \underline{0.0818} & 0.0246 & 0.0317 \\ \cmidrule{2-14}
& \ce{\textbf{IntReg (Ours)}} & \ce{\textbf{0.0495}} & \ce{\textbf{0.0750}\sig} & \ce{\textbf{0.0254}\sig} & \ce{\textbf{0.0318}\sig} & \ce{\textbf{0.0376}\sig} & \ce{\textbf{0.0615}\sig} & \ce{\textbf{0.0189}} & \ce{\textbf{0.0248}\sig} & \ce{\textbf{0.0574}\sig} & \ce{\textbf{0.0860}\sig} & \ce{\textbf{0.0270}} & \ce{\textbf{0.0334}\sig} \\
% & Gain (\%)     & 2.70 & 4.22 & 11.58 & 5.54 & 4.73 & 7.46 & 6.19 & 7.19 & 5.51 & 5.10 & 2.93 & 4.70 \\
\midrule
\multirow{10}{*}{Yelp}
& Vanilla       & 0.0112 & 0.0185 & 0.0056 & 0.0075 & 0.0190 & 0.0327 & 0.0092 & 0.0126 & 0.0391 & 0.0510 & 0.0280 & 0.0310 \\ \cmidrule{2-14}
& LLM2X         & 0.0231 & 0.0372 & 0.0117 & 0.0152 & 0.0410 & 0.0685 & 0.0205 & 0.0273 & 0.0624 & 0.0899 & \underline{0.0378} & 0.0447 \\
& LLMEmb        & 0.0395 & 0.0646 & 0.0202 & 0.0265 & 0.0464 & 0.0772 & 0.0234 & 0.0311 & 0.0549 & 0.0846 & 0.0297 & 0.0372 \\
& AlphaFuse     & 0.0448 & 0.0701 & 0.0249 & 0.0313 & 0.0457 & 0.0755 & 0.0229 & 0.0304 & 0.0625 & 0.0912 & 0.0375 & 0.0448 \\
& AlphaRec      & 0.0383 & 0.0639 & 0.0191 & 0.0255 & 0.0481 & 0.0801 & 0.0240 & 0.0320 & 0.0584 & 0.0897 & 0.0314 & 0.0393 \\
& FCRLLM        & \underline{0.0543} & \underline{0.0856} & \underline{0.0286} & \underline{0.0369} & \underline{0.0515} & \underline{0.0826} & \underline{0.0242} & \underline{0.0324} & 0.0624 & \underline{0.0924} & 0.0365 & 0.0440 \\
& ACE           & 0.0342 & 0.0556 & 0.0177 & 0.0231 & 0.0456 & 0.0748 & 0.0229 & 0.0302 & \underline{0.0627} & 0.0911 & \underline{0.0378} & \underline{0.0450} \\ \cmidrule{2-14}
& \ce{\textbf{IntReg (Ours)}} & \ce{\textbf{0.0587}\sig} & \ce{\textbf{0.0900}\sig} & \ce{\textbf{0.0316}\sig} & \ce{\textbf{0.0394}\sig} & \ce{\textbf{0.0545}\sig} & \ce{\textbf{0.0868}\sig} & \ce{\textbf{0.0277}\sig} & \ce{\textbf{0.0358}\sig} & \ce{\textbf{0.0648}\sig} & \ce{\textbf{0.0943}\sig} & \ce{\textbf{0.0391}\sig} & \ce{\textbf{0.0467}\sig} \\
% & Gain (\%)     & 8.17 & 5.10 & 10.50 & 6.87 & 5.83 & 5.09 & 14.60 & 6.76 & 3.35 & 2.06 & 3.44 & 3.78 \\
\bottomrule
\end{tabular}
\vspace{-3mm}
\end{table*}

\noindent
\textbf{Datasets}.
We conduct extensive experiments on four real-world datasets. (i) For the e-commerce domain, we use three subcategories from the Amazon review datasets\footnote{\url{https://jmcauley.ucsd.edu/data/amazon/}}~\cite{sigir/McAuleyTSH15Amazonreview}: Beauty, Toys, and Sports. (ii) For the point-of-interest domain, we use the Yelp 2018 dataset\footnote{\url{https://business.yelp.com/data/resources/open-dataset/}}. Specifically, we use title, brand, category, and description as item metadata for the Amazon review datasets; name, city, state, stars, and categories for the Yelp 2018 dataset. Following prior work~\cite{KangM18SASRec, WWZ00025LLMEmb, Liu0WLLM-ESR}, we adopt the 5-core setting, where users and items with fewer than five interactions are removed. Detailed statistics for the preprocessed datasets are summarized in Table~\ref{tab:dataset}.

\vspace{0.5mm}
\noindent
\textbf{SR Backbones}.
We evaluate IntReg using three representative sequential recommendation backbones. \textbf{GRU4Rec}~\cite{HidasiKBT15GRU4Rec} leverages gated recurrent units (GRUs) to model users' sequential behavior. \textbf{BERT4Rec}~\cite{SunLWPLOJ19BERT4Rec} builds on the BERT~\cite{DevlinCLT19BERT} architecture, using a bidirectional Transformer to capture user interactions. \textbf{SASRec}~\cite{KangM18SASRec} employs a unidirectional self-attention mechanism to model sequential dependencies. 

\vspace{0.5mm}
\noindent
\textbf{Baseline Models}.
For collaborative sequence representations, we consider a diverse set of LLM-as-Extractor models that adopt different strategies for incorporating LLM-derived embeddings. Specifically, \textbf{LLM2X}~\cite{LLM2X} directly applies PCA to compress LLM embeddings and feeds them into SR backbones without further transformation. \textbf{LLMEmb}~\cite{WWZ00025LLMEmb} adapts LLM embeddings through supervised contrastive learning followed by a linear transformation. In our experiments, we use \textit{text-embedding-3-large} without fine-tuning, while retaining the same PCA-based compression and linear adaptation. \textbf{AlphaFuse}~\cite{Hu0LC0025Alphafuse} decomposes LLM embeddings into semantic-rich and semantic-sparse subspaces via SVD, replacing the latter with learnable ID embeddings while keeping the former frozen. \textbf{AlphaRec}~\cite{AlphaRec} transforms LLM-derived embeddings using a two-layer MLP with LeakyReLU activation. \textbf{FCRLLM}~\cite{HeoLKK26FCRLLM} refines LLM-derived representations by aligning collaborative and semantic information at the feature level. Finally, \textbf{ACE}~\cite{SIGIR_ACE} adjusts the geometry of LLM-derived embeddings through a linear autoencoder to control embedding anisotropy.

\vspace{0.5mm}
\noindent
\textbf{Evaluation Protocol and Metrics}.
Following ~\cite{KangM18SASRec, WWZ00025LLMEmb}, we adopt the \textit{leave-one-out} strategy to split train, validation, and test sets. We evaluate all models under a \textit{full ranking} setting over the entire item set to test ranking ability more accurately. For evaluation metrics, we employ top-$k$ Hit Ratio (H@$k$) and Normalized Discounted Cumulative Gain (N@$k$) with $k=\{10, 20\}$. 
Following~\cite{HeoLKK26FCRLLM}, we analyze performance by both target item popularity and user activity. For item popularity, sequences whose target item falls within the top 20\% most popular items are classified as `Head', while the rest are `Tail'. For user activity, users in the top 20\% by interaction history length are classified as `Head', while the rest are `Tail'.

\vspace{0.5mm}
\noindent
\textbf{Implementation Details}.
We implement all models on top of the open-source framework RecBole~\cite{ZhaoMHLCPLLWTMF21RecBole}. All item semantic embeddings are precomputed offline using \textit{text-embedding-3-large} from OpenAI and kept frozen during training. For intent pool generation, we use \textit{gpt-5-2025-08-07} to generate and refine domain-specific natural-language intents for each dataset. In addition, we further validate IntReg using two different LLM encoders \textit{NV-Embed-v2}~\cite{Lee0XRSCP25NVEmbed} and \textit{Qwen3-Embedding-8B}~\cite{qwen3emb} to demonstrate its generalizability. For all SR backbones, we set the hidden dimension to 256 and the maximum sequence length to 50. All models are trained with the Adam optimizer and a batch size of 256, and we set the learning rate to $1e^{-3}$. All models are trained for up to 300 epochs and early-stopped with a patience of 10 based on the validation NDCG@10. For all baseline models, we follow the hyperparameter settings reported in the original papers. If such details are not provided, we thoroughly tune them in accordance with the authors’ guidelines. For IntReg, we first search for the target standard deviation ${\sigma_{\text{tar}}} \in \{0.05, 0.1, 0.2\}$. We then conduct a grid search over the temperatures $\tau_{\text{int}} \in \{0.1, 0.5, 1, 5, 10\}$ and $\tau_{\text{mix}} \in \{0.05, 0.1, 0.3, 0.5\}$, and the regularization scale $\lambda \in \{0.1, 0.5, 1, 2.5\}$. All results are averaged over three runs with different seeds, and we conduct the significance test using a one-tailed paired t-test. 

\section{Experimental Results}\label{sec:results}
\begin{figure}[t]\small
\begin{subfigure}{\linewidth}
\centering
\includegraphics[width=0.96\linewidth]{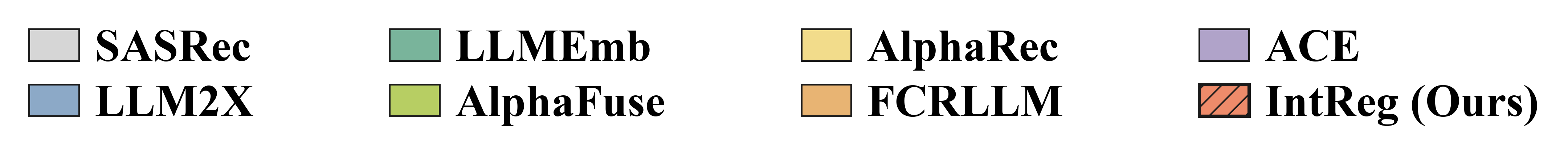}
\\[1mm]
\begin{subfigure}{0.495\linewidth}
    \centering
    \includegraphics[width=\linewidth]{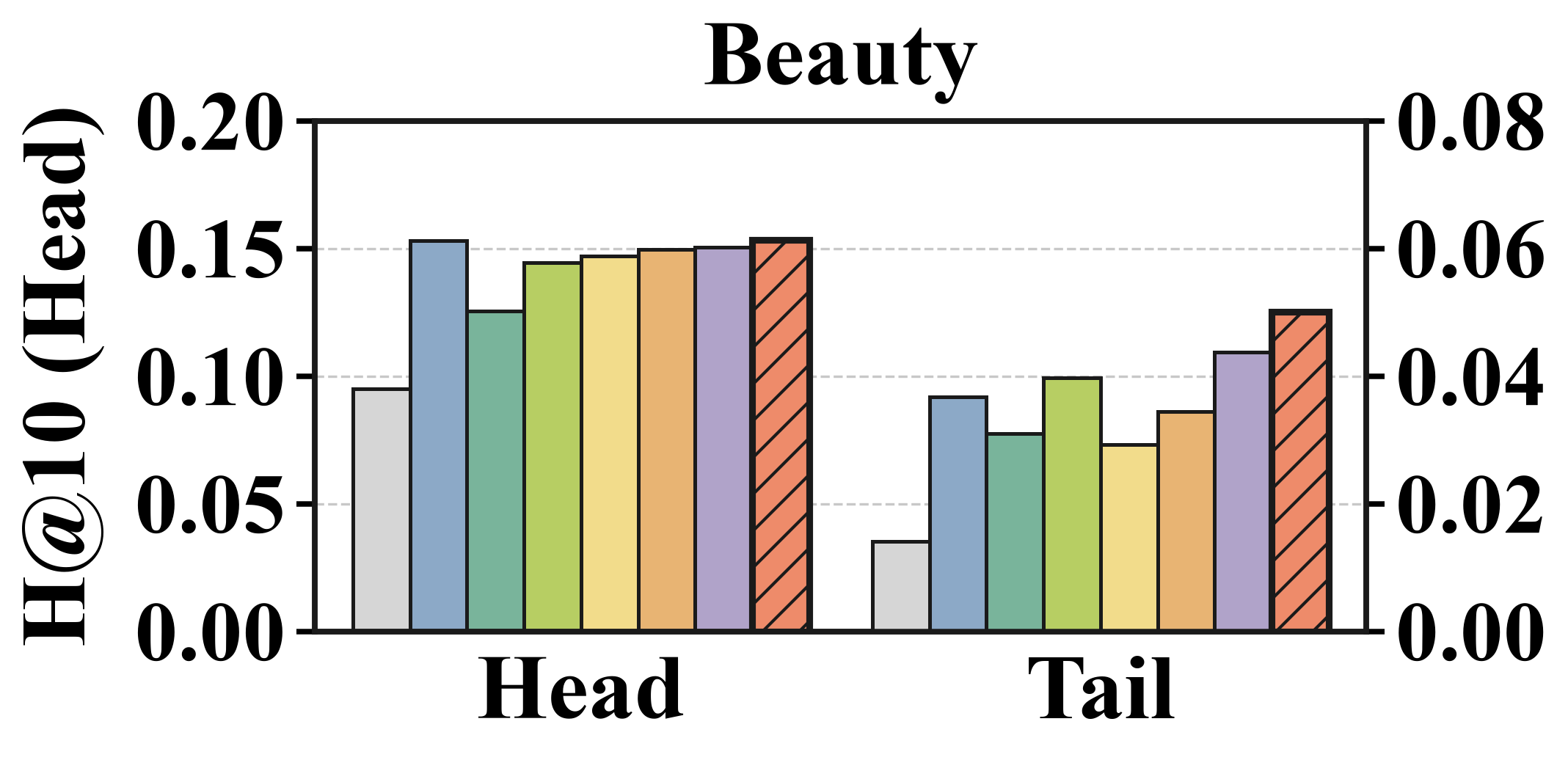}
\end{subfigure}
\hfill
\begin{subfigure}{0.495\linewidth}
    \centering
    \includegraphics[width=\linewidth]{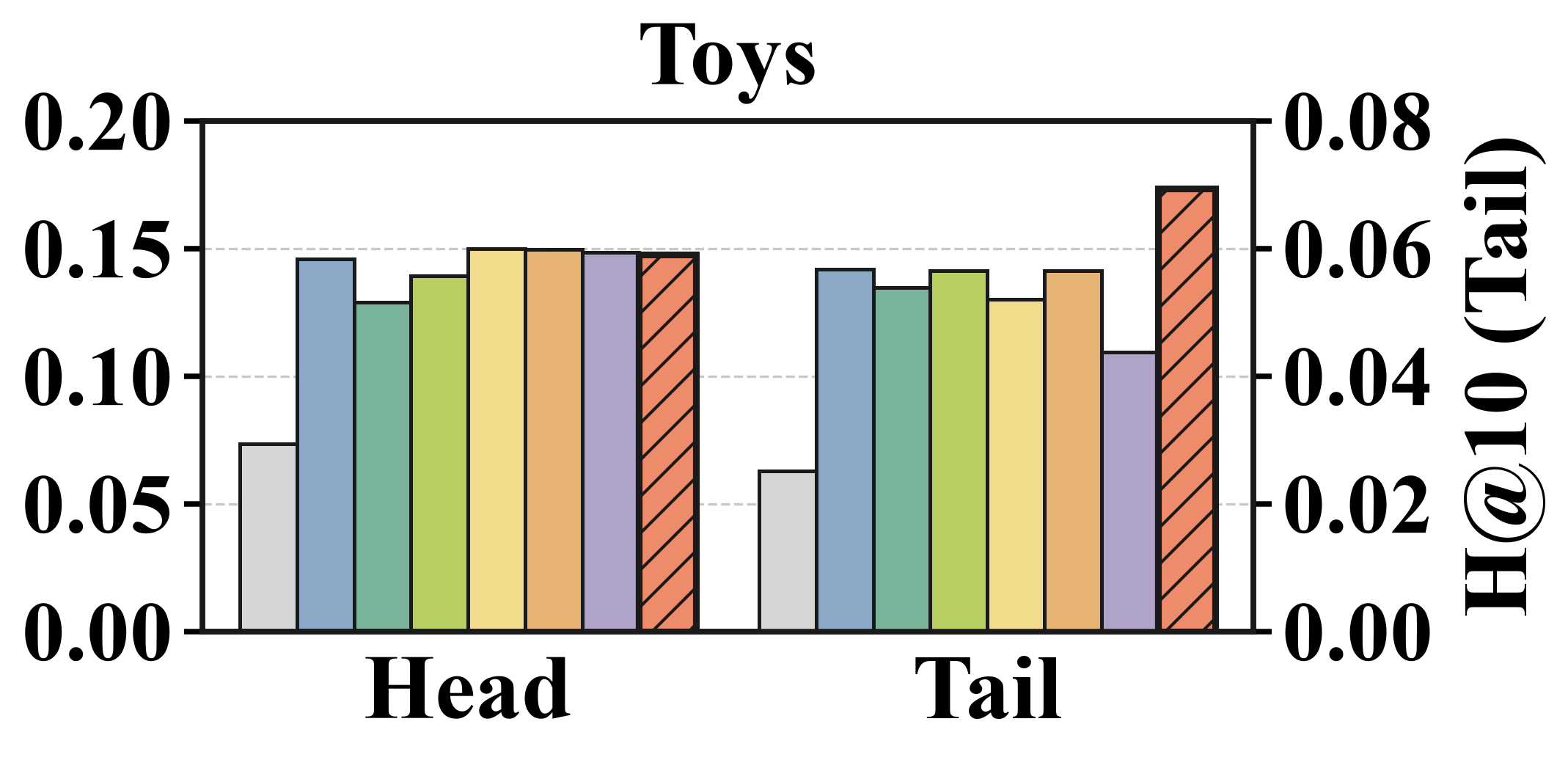}
\end{subfigure}
% \vspace{-4mm}
\caption{Item popularity}
\label{fig:head_tail_item}
\end{subfigure}
\\[1mm]
\begin{subfigure}{\linewidth}
\centering
\begin{subfigure}{0.495\linewidth}
    \centering
    \includegraphics[width=\linewidth]{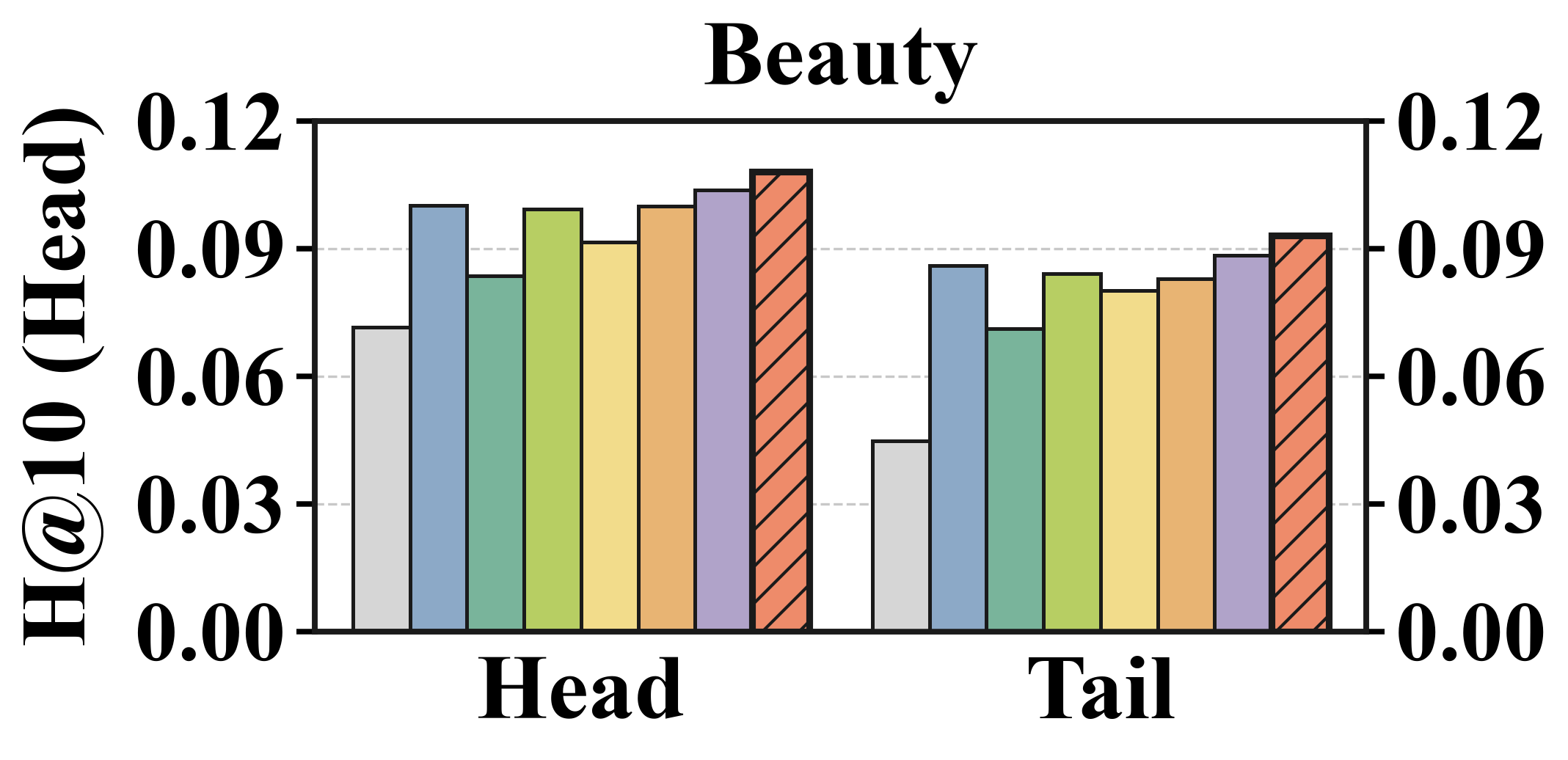}
\end{subfigure}
\hfill
\begin{subfigure}{0.495\linewidth}
    \centering
    \includegraphics[width=\linewidth]{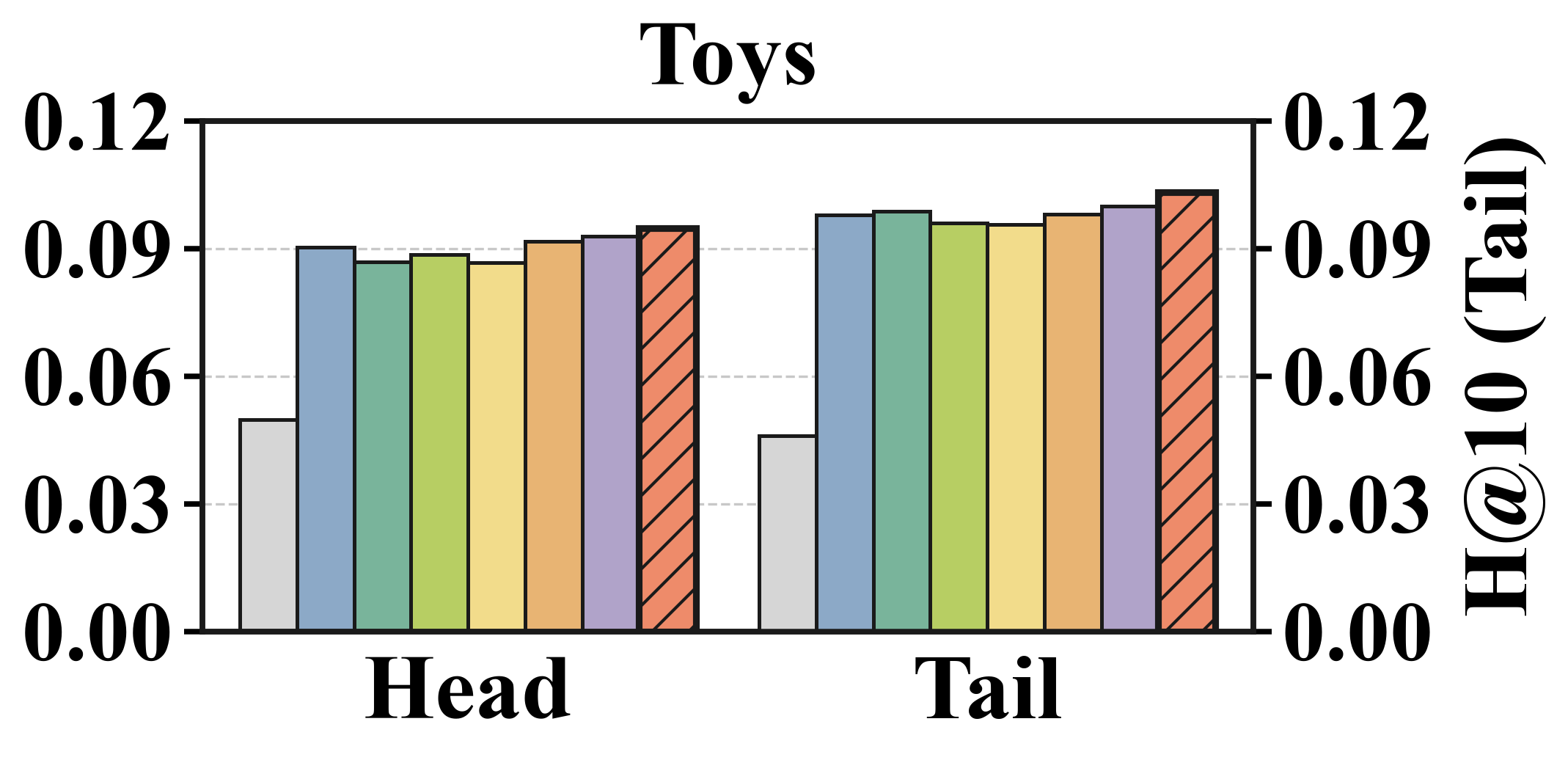}
\end{subfigure}
\vspace{-4mm}
\caption{User activity}
\label{fig:head_tail_user}
\end{subfigure}

\vspace{-2mm}
\caption{Performance comparison by target item popularity and user activity on the Beauty and Toys datasets using SASRec. Head items are the top 20\% most popular items, and the rest are tail items; head users are the top 20\% with the longest interaction sequences, and the rest are tail users.}
\label{fig:head_tail}
\vspace{-3mm}
\end{figure}

% \begin{figure}[t]\small
% \begin{subfigure}{\linewidth}
% \centering
% \begin{subfigure}{0.47\linewidth}
%     \centering
%     \includegraphics[width=\linewidth]{Figures/Fig_hparam_tauc_beauty.png}
% \end{subfigure}
% \hfill
% \begin{subfigure}{0.47\linewidth}
%     \centering
%     \includegraphics[width=\linewidth]{Figures/Fig_hparam_tauc_toys.png}
% \end{subfigure}
% \vspace{-1mm}
% \caption{Intent-conditioned distribution temperature ($\tau_c$)}
% \end{subfigure}

% \vspace{1mm}

% \begin{subfigure}{\linewidth}
% \centering
% \begin{subfigure}{0.47\linewidth}
%     \centering
%     \includegraphics[width=\linewidth]{Figures/Fig_hparam_taui_beauty.png}
% \end{subfigure}
% \hfill
% \begin{subfigure}{0.47\linewidth}
%     \centering
%     \includegraphics[width=\linewidth]{Figures/Fig_hparam_taui_beauty.png}
% \end{subfigure}
% \vspace{-1mm}
% \caption{Semantic distribution temperature ($\tau_i$)}
% \end{subfigure}

% \vspace{-2mm}

% \caption{Performance of IntReg over varying temperature of intent-conditioned item distribution $\tau_c$, (b) temperature of semantic distribution $\tau_i$.}\label{fig:hyperparameter}
% \vspace{-3mm}
% \end{figure}
\subsection{Overall Performance}
Table~\ref{tab:main} shows the overall performance comparison of IntReg with six LLM-as-Extractor models across three SR backbones on four real-world datasets. Here, we find three key observations. 

\noindent
(i) All LLM-as-Extractor models substantially outperform the vanilla backbones across every setting, confirming that LLM semantics provide value beyond what interactions alone can supply.

% \noindent
% (ii) IntReg consistently achieves the best performance across all datasets, backbones, and evaluation metrics, outperforming the best competitive baseline in all 48 dataset--backbone--metric combinations with relative improvements up to $14.6\%$. The gains are statistically significant in nearly all combinations, indicating that intent-guided semantic regularization reliably complements behavior-driven learning rather than benefiting particular settings by chance.

% \noindent
% (iii) The gains of IntReg remain consistent across different datasets and SR architectures, indicating that its effectiveness is not tied to a particular collaborative modeling or data characteristic. IntReg improves all three backbones, including GRU4Rec~\cite{HidasiKBT15GRU4Rec}, BERT4Rec~\cite{SunLWPLOJ19BERT4Rec}, and SASRec~\cite{KangM18SASRec}. Notably, the gains are particularly pronounced on BERT4Rec for Toys, reaching $13.0\%$ in H@10, and on Yelp, where the improvement reaches $14.6\%$ in N@10. This suggests that the semantic guidance provided by IntReg complements different mechanisms for learning sequential patterns.
\noindent 
(ii) IntReg consistently achieves the best performance across all datasets, backbones, and evaluation metrics, outperforming the best competitive baseline in all 48 dataset--backbone--metric combinations with relative improvements of up to $14.5\%$. The gains are statistically significant in nearly all combinations and remain consistent across different datasets and SR architectures, indicating that IntReg reliably complements behavior-driven learning rather than benefiting particular settings or collaborative modeling mechanisms. In particular, IntReg improves all three backbones, including GRU4Rec~\cite{HidasiKBT15GRU4Rec}, BERT4Rec~\cite{SunLWPLOJ19BERT4Rec}, and SASRec~\cite{KangM18SASRec}. Notably, the gains are particularly pronounced on BERT4Rec for Toys, reaching $13.0\%$ in H@10, and on Yelp, where the improvement reaches $14.5\%$ in N@10. These results suggest that the semantic guidance provided by IntReg effectively complements different mechanisms for learning sequential patterns across diverse data characteristics.

\noindent
(iii) IntReg consistently outperforms more sophisticated LLM-as-Extractor models. Methods such as FCRLLM and ACE go beyond direct LLM-based initialization by explicitly refining or preserving LLM-derived representations. The further gains achieved by IntReg suggest that representation-level enhancement alone is insufficient, highlighting the benefit of maintaining LLM semantics as persistent, intent-level guidance throughout behavior-driven learning.

\subsection{Group Performance}
Overall accuracy can mask where the gains actually come from, since popular items and active users dominate the evaluation. To examine this, we partition the test instances along two axes and compare IntReg with the baselines using SASRec (Figure~\ref{fig:head_tail}).

\noindent
\textbf{Performance by Item Popularity}.
Figure~\ref{fig:head_tail_item} shows the performance according to target item popularity, dividing items into head and tail groups. For head items, IntReg performs comparably to the strongest baselines, whereas its advantage becomes substantially more pronounced for tail items, improving H@10 by $14.7\%$ and $22.4\%$ over the strongest baseline on Beauty and Toys, respectively. Notably, these gains are achieved without sacrificing head-item performance, indicating that semantic regularization does not come at the expense of the collaborative signal where it is already reliable. This pattern is consistent with our motivation: an item observed only a few times cannot be positioned reliably from its own interactions, and the intent it shares with other items supplies the evidence that its own occurrences cannot.

\vspace{0.5mm}
\noindent
\textbf{Performance by User Activity}.
The previous analysis showed that IntReg benefits items with few interactions. A natural question is whether the same holds when the sparsity lies on the user side, since the semantic reference is constructed from a user's own history and may itself become unreliable when that history is short. As shown in Figure~\ref{fig:head_tail_user}, IntReg improves H@10 over the strongest baseline for both groups: by $5.3\%$ and $3.3\%$ for tail users on Beauty and Toys, and by $4.1\%$ and $2.1\%$ for head users. The improvement does not diminish for tail users, suggesting that even a short history can provide sufficient cues to identify the intents at work, as the reference is expressed through factors shared across many items rather than estimated from the user's interactions alone.

\begin{table}[t]\small
\centering
\caption{Ablation study of IntReg-equipped SASRec on the Beauty and Toys datasets. All variants include embedding normalization. The best and the second-best results are marked in \textbf{bold} and \underline{underlined}, respectively.}
\label{tab:ablation}
\renewcommand{\arraystretch}{1.08}
\begin{tabular}{l|cc|cc}
\toprule
\multicolumn{1}{c|}{\multirow{2.5}{*}{\textbf{Model}}}
& \multicolumn{2}{c|}{\textbf{Beauty}}
& \multicolumn{2}{c}{\textbf{Toys}} \\

& H@10 & N@10 & H@10 & N@10 \\
\midrule
\ce{\textbf{IntReg (Ours)}}
& \ce{\textbf{0.0969}} & \ce{\textbf{0.0451}}
& \ce{\textbf{0.1022}} & \ce{\textbf{0.0473}} \\
\midrule
LLM2X
& 0.0894 & 0.0421
& 0.0945 & 0.0438 \\
\quad + Embedding Normalization
& 0.0920 & 0.0432
& 0.0973 & 0.0459 \\
\midrule
\multicolumn{5}{l}{\textit{Semantic Guidance}} \\
\quad w/o Intent Pool
& 0.0943 & 0.0438
& 0.1004 & 0.0460 \\
\quad w/o Target Conditioning
& 0.0954 & 0.0443
& 0.1014 & 0.0465 \\
\quad w/o Intent Mixture
& \underline{0.0959} & \underline{0.0445}
& \underline{0.1016} & \underline{0.0466} \\
\midrule
\multicolumn{5}{l}{\textit{Adaptive Weighting}} \\
\quad w/o Adaptive Strength
& 0.0951 & 0.0439
& 0.1010 & 0.0462 \\
\bottomrule
\end{tabular}
% \vspace{-3mm}
\end{table}

%\begin{table}[t]
% \centering
% \caption{Ablation study of IntReg on the Beauty and Toys datasets.
% Best and second-best results are marked in \textbf{bold} and \underline{underline}, respectively.}
% \label{tab:ablation}
% \resizebox{\columnwidth}{!}{
% \begin{tabular}{l|cc|cc}
% \toprule
% \multicolumn{1}{c|}{\multirow{2.5}{*}{\textbf{Model}}}
% & \multicolumn{2}{c|}{\textbf{Beauty}}
% & \multicolumn{2}{c}{\textbf{Toys}} \\
% \cmidrule{2-5}
% & R@10 & N@10 & R@10 & N@10 \\
% \midrule

% \textbf{IntReg (Ours)}
% & \textbf{0.0969} & \textbf{0.0451}
% & \textbf{0.1022} & \textbf{0.0473} \\

% \midrule

% LLM2X
% & 0.0894 & 0.0421
% & 0.0945 & 0.0438 \\

% \quad + Embedding Normalization
% & 0.0920 & 0.0432
% & 0.0973 & 0.0459 \\

% \midrule

% \multicolumn{5}{l}{\textit{Semantic Teacher}} \\

% \quad Direct Item Teacher
% & 0.0943 & 0.0438
% & 0.1004 & 0.0460 \\

% \quad Mean-pooled Teacher
% & 0.0954 & 0.0443
% & 0.1014 & 0.0465 \\

% \quad Single-Intent Teacher
% & \underline{0.0959} & \underline{0.0445}
% & \underline{0.1016} & \underline{0.0466} \\

% \midrule

% \multicolumn{5}{l}{\textit{Adaptive Weighting}} \\

% \quad Fixed Weight
% & 0.0951 & 0.0439
% & 0.1010 & 0.0462 \\

% \bottomrule
% \end{tabular}
% }
% \end{table}

\subsection{In-depth Analysis}
\noindent
\textbf{Ablation Study}.
Table~\ref{tab:ablation} examines the contribution of each component of IntReg on the Beauty and Toys datasets. As the collaborative view of IntReg is built upon LLM2X, we begin by examining the effect of embedding normalization on its LLM representations.

\noindent
(i) \emph{Embedding normalization} provides a stronger starting point for semantic regularization. Applying it to the LLM2X-based collaborative view improves H@10 from 0.0894 to 0.0920 on Beauty and from 0.0945 to 0.0973 on Toys, confirming the importance of adjusting the scale of LLM-derived embeddings before behavior-driven optimization. All remaining variants are built on this setting.

\noindent
(ii) \emph{Supervision through intents} is what makes the semantic guidance useful. \textit{w/o Intent Pool} bypasses the pool entirely, scoring items directly against the semantic sequence representation $\mathbf{u}^{\text{sem}}$ to form the semantic item distribution. It performs worst among the three variants on both datasets, consistent with our motivation that an item-level reference constrains the same granularity that interactions already supervise, whereas routing supervision through intents supplies guidance that the collaborative signal cannot.

\noindent
(iii) \emph{Both components of the intent mixture} contribute. \textit{w/o Target Conditioning} builds $\mathbf{u}^{\text{sem}}$ by mean-pooling the history instead of weighting it by similarity to the target, and \textit{w/o Intent Mixture} discards the intent mixture weights and uses only the top-1 intent. Each degrades performance relative to the full model, confirming that historical items contribute differently to the current prediction and that a sequence is not adequately described by a single intent. While the individual effects are modest, combining both components consistently yields the best performance across datasets.

\noindent
(iv) \emph{Adaptive weighting} further improves the effectiveness of semantic regularization. Replacing the adaptive weight with a fixed regularization strength reduces performance across both datasets and metrics. This confirms that semantic guidance should not be imposed uniformly across sequences. Instead, adapting its strength per sequence allows IntReg to balance semantic and behavioral signals according to their degree of agreement.

\begin{table}[t]\small
\caption{Performance with NV-Embed-v2~\cite{Lee0XRSCP25NVEmbed} and Qwen3-Embedding-8B~\cite{qwen3emb} as LLM encoders on Beauty and Toys, using SASRec backbone. The best and the second-best results are in \textbf{bold} and \underline{underlined}, respectively.}
\label{tab:llm_backbone}
% \vspace{-3mm}
\begin{tabularx}{\columnwidth}{c|c|YY|YY}
\toprule
\multirow{2.1}{*}{\textbf{Dataset}} & \multirow{2.1}{*}{\textbf{Model}}
& \multicolumn{2}{c|}{\textbf{NV-Embed-v2}}
& \multicolumn{2}{c}{\textbf{Qwen3-8B}} \\
& & H@10 & N@10 & H@10 & N@10 \\
\midrule
\multirow{7}{*}{Beauty}
& LLM2X         & 0.0840 & 0.0400 & 0.0826 & 0.0392 \\
& LLMEmb        & 0.0704 & 0.0334 & 0.0686 & 0.0328 \\
& AlphaFuse     & 0.0842 & \underline{0.0411} & 0.0835 & 0.0403 \\
& AlphaRec      & 0.0785 & 0.0388 & 0.0793 & 0.0386 \\
& FCRLLM        & 0.0813 & 0.0388 & 0.0795 & 0.0380 \\
& ACE           & \underline{0.0864} & 0.0407 & \underline{0.0883} & \underline{0.0410} \\ \cmidrule{2-6}
& \ce{\textbf{IntReg (Ours)}} & \ce{\textbf{0.0934}} & \ce{\textbf{0.0434}} & \ce{\textbf{0.0936}} & \ce{\textbf{0.0435}} \\
\midrule
\multirow{7}{*}{Toys}
& LLM2X         & 0.0906 & 0.0440 & \underline{0.0927} & \underline{0.0445} \\
& LLMEmb        & 0.0805 & 0.0378 & 0.0781 & 0.0366 \\
& AlphaFuse     & 0.0913 & 0.0425 & 0.0914 & 0.0434 \\
& AlphaRec      & 0.0911 & 0.0428 & 0.0899 & 0.0428 \\
& FCRLLM        & 0.0895 & 0.0421 & 0.0893 & 0.0427 \\
& ACE           & \underline{0.0967} & \underline{0.0454} & 0.0910 & 0.0432 \\ \cmidrule{2-6}
& \ce{\textbf{IntReg (Ours)}} & \ce{\textbf{0.0978}} & \ce{\textbf{0.0461}} & \ce{\textbf{0.0966}} & \ce{\textbf{0.0455}} \\
\bottomrule
\end{tabularx}
% \vspace{-4mm}
\end{table}

\vspace{0.5mm}
\noindent
\textbf{Various LLM Encoders}.
To examine whether the effectiveness of IntReg-equipped SASRec depends on a specific LLM encoder, we further evaluate it using item and intent embeddings generated by NV-Embed-v2~\cite{Lee0XRSCP25NVEmbed} and Qwen3-Embedding-8B~\cite{qwen3emb}.
As shown in Table~\ref{tab:llm_backbone}, IntReg achieves the best performance across both datasets and both encoders. In particular, IntReg outperforms the strongest baselines in H@10 by up to 8.1\% with NV-Embed-v2 and 6.0\% with Qwen3-Embedding-8B. Notably, the strongest baseline changes with the encoder: ACE leads under NV-Embed-v2 on both datasets, while LLM2X does so on Toys under Qwen3-Embedding-8B. These results demonstrate that the benefit of intent-guided semantic regularization is not specific to a particular LLM embedding space and generalizes across different LLM-derived representations.

\begin{figure}[t]\small
\centering
\begin{subfigure}{0.495\linewidth}
    \centering
    \includegraphics[width=\linewidth]{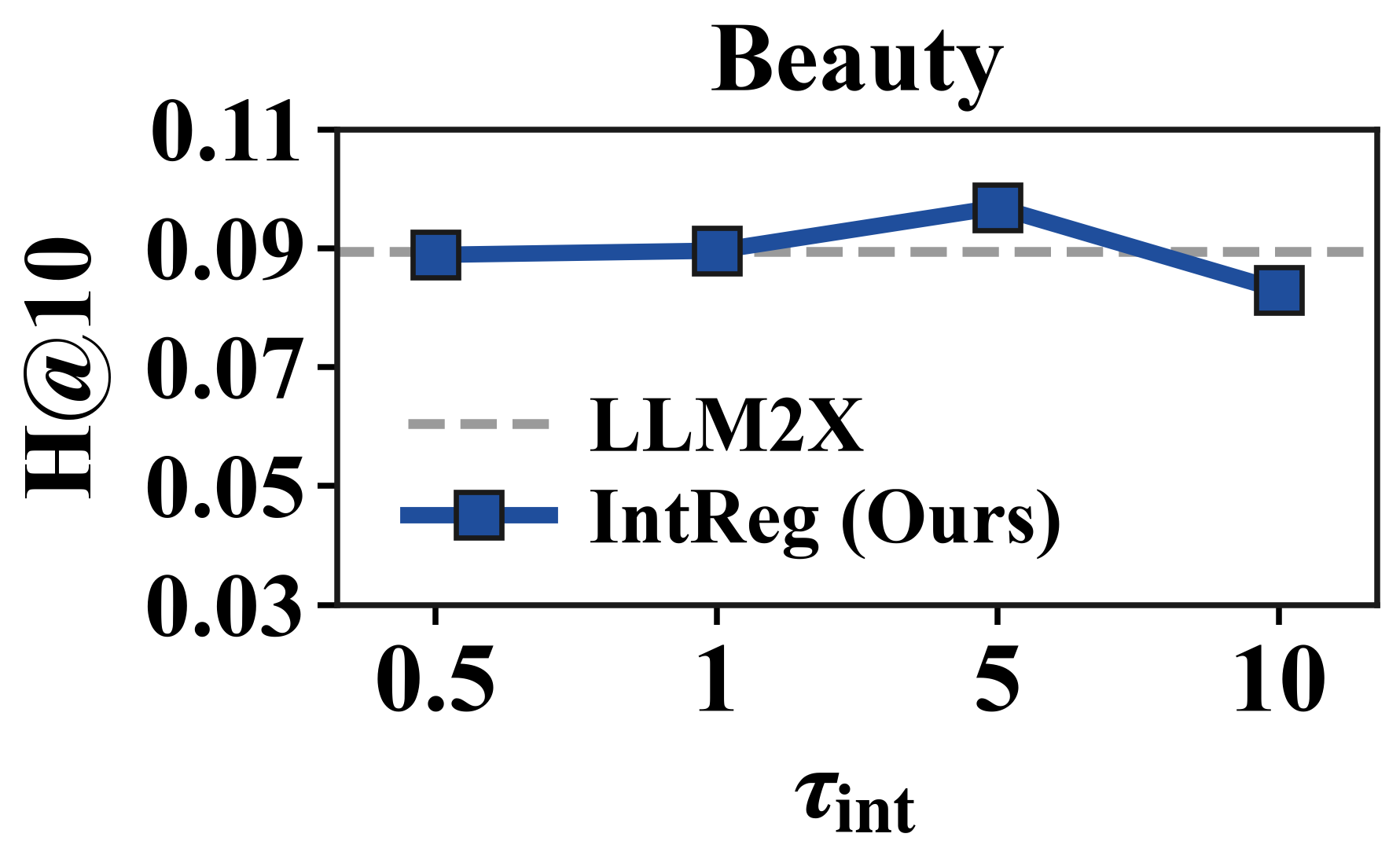}
\end{subfigure}
\hfill
\begin{subfigure}{0.495\linewidth}
    \centering
    \includegraphics[width=\linewidth]{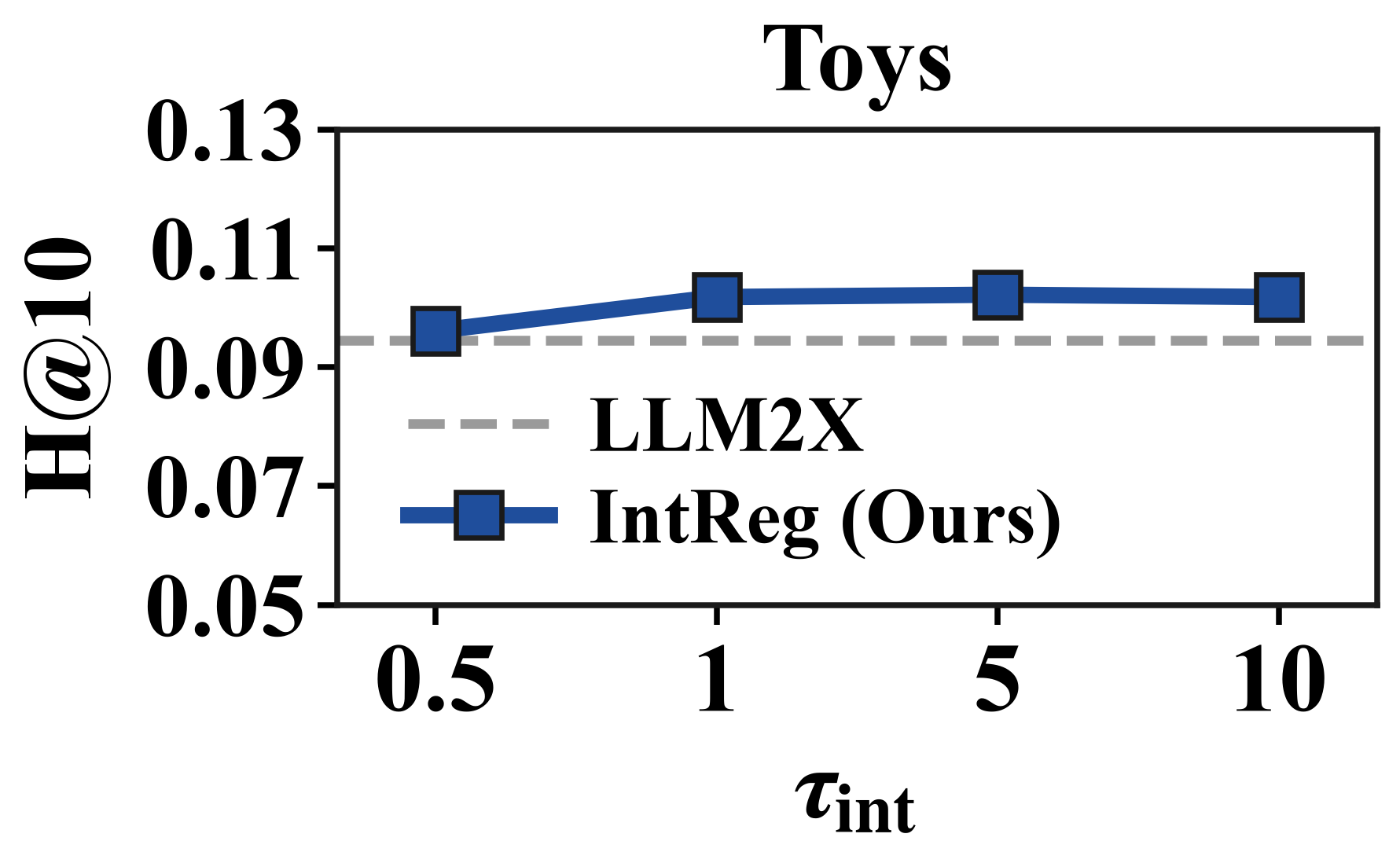}
\end{subfigure}
\vspace{-3mm}
\caption{Performance of IntReg with SASRec backbone over varying temperature of intent-conditioned item distribution $\tau_{\text{int}}$ on the Beauty and Toys datasets.}
\label{fig:hparam_tau_int}
\vspace{-3mm}
\end{figure}

\begin{figure}[t]\small
\centering
\begin{subfigure}{0.495\linewidth}
    \centering
    \includegraphics[width=\linewidth]{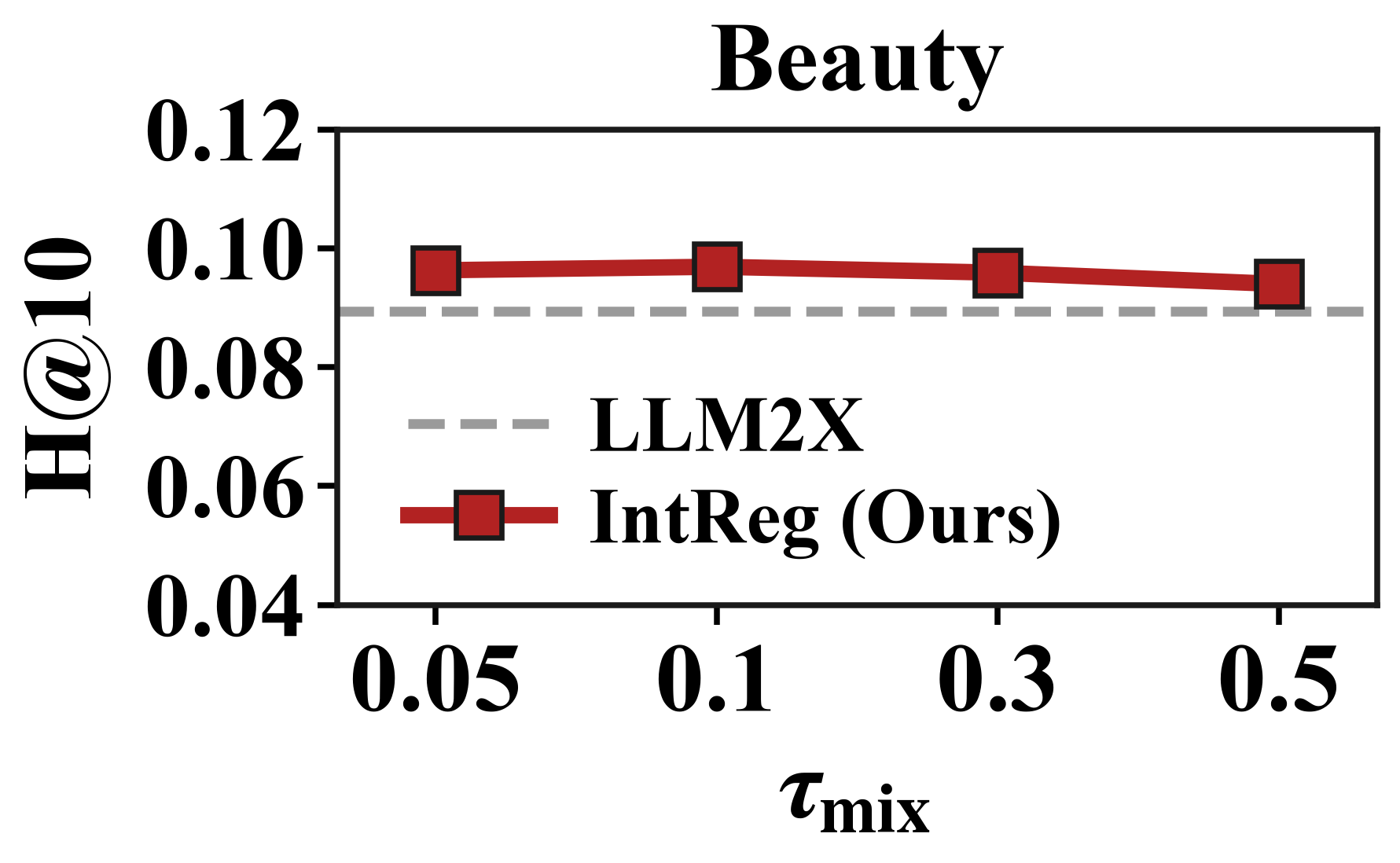}
\end{subfigure}
\hfill
\begin{subfigure}{0.495\linewidth}
    \centering
    \includegraphics[width=\linewidth]{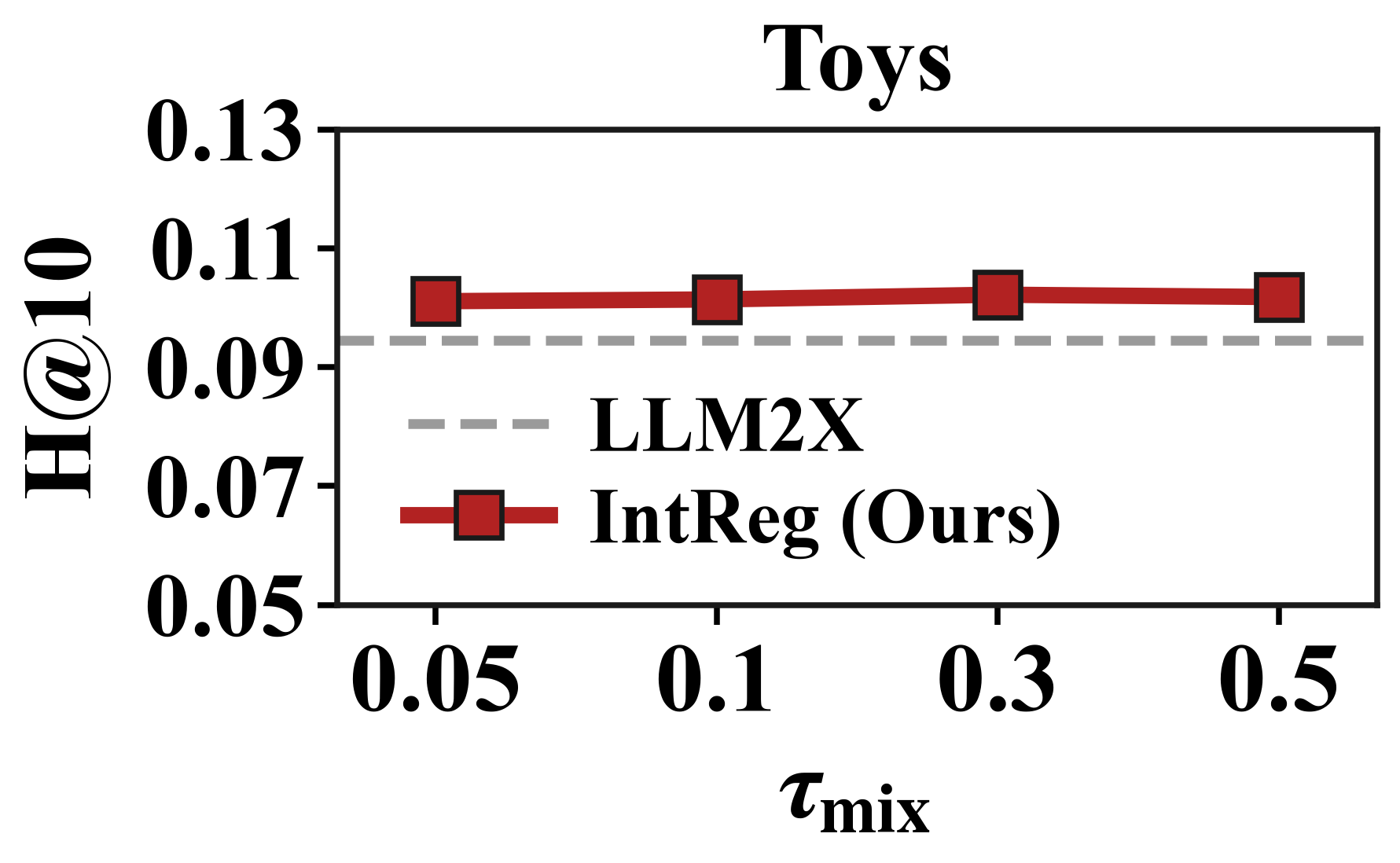}
\end{subfigure}
\vspace{-3mm}
\caption{Performance of IntReg with SASRec backbone over varying temperature of sequence-specific intent mixture weights $\tau_{\text{mix}}$ on the Beauty and Toys datasets.}
\label{fig:hparam_tau_mix}
\vspace{-3mm}
\end{figure}

\begin{figure}[t]\small
\centering
\begin{subfigure}{0.495\linewidth}
    \centering
    \includegraphics[width=\linewidth]{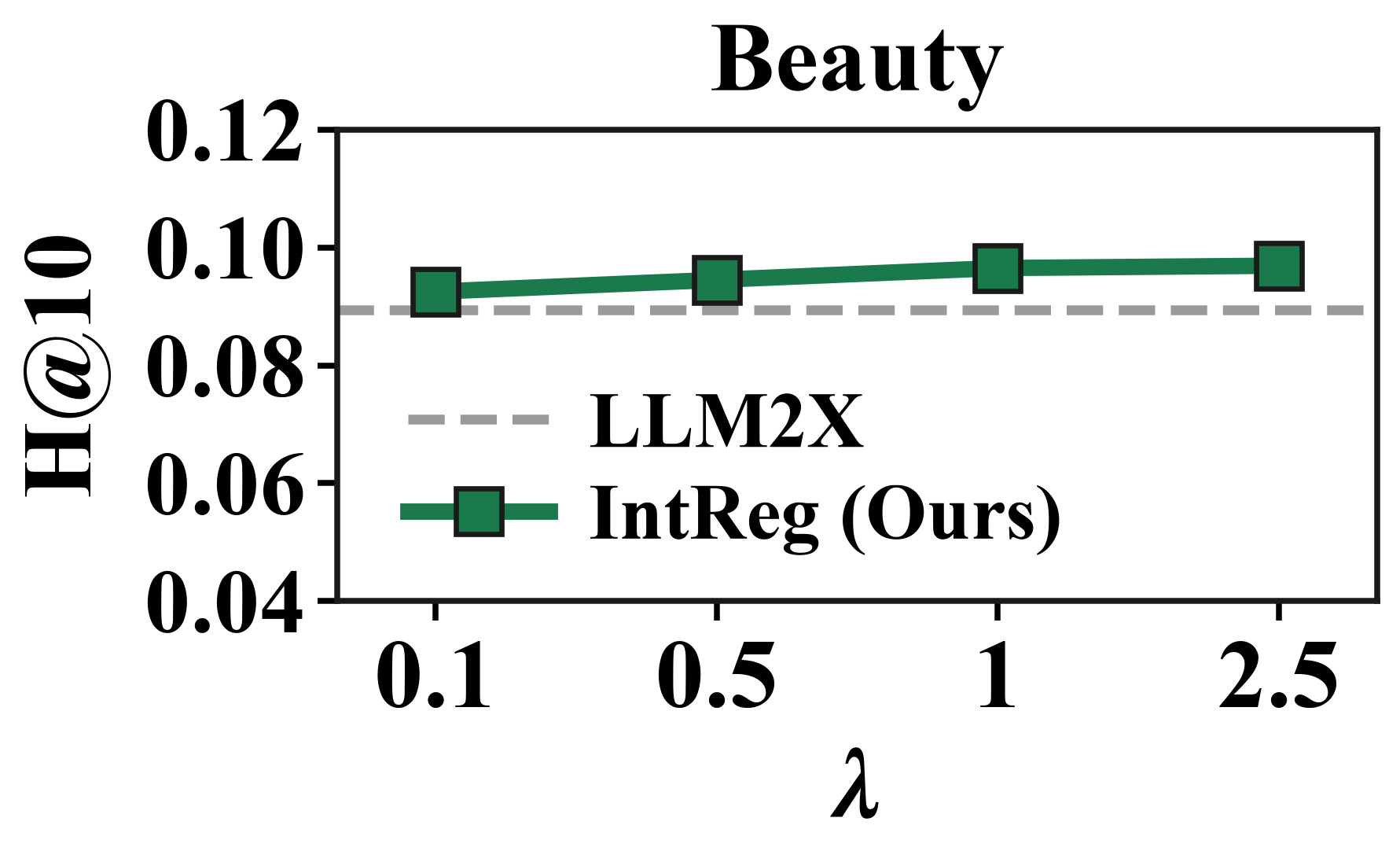}
\end{subfigure}
\hfill
\begin{subfigure}{0.495\linewidth}
    \centering
    \includegraphics[width=\linewidth]{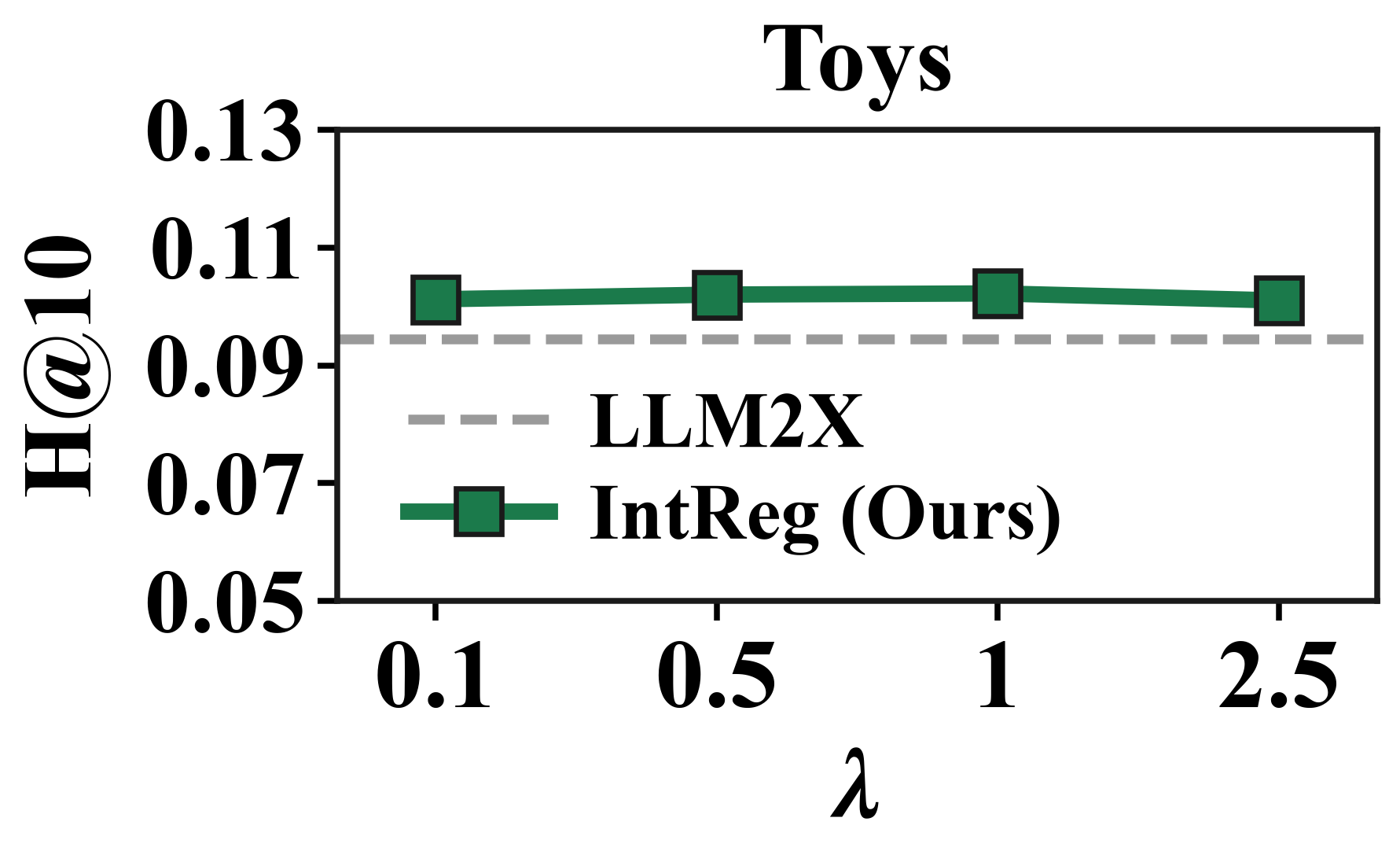}
\end{subfigure}
\vspace{-4mm}
\caption{Performance of IntReg with SASRec backbone over varying regularization scale parameter $\lambda$ for regularization weights on the Beauty and Toys datasets.}
\label{fig:hparam_lambda}

\vspace{-3mm}
\end{figure}

\vspace{0.5mm}
\noindent
\textbf{Hyperparameter Sensitivity}.
We analyze IntReg's sensitivity to the two temperatures that shape the semantic distribution and to the regularization scale. As shown in Figure~\ref{fig:hparam_tau_int}, $\tau_{\text{int}}$, which controls the sharpness of each intent-conditioned distribution, has a clear effect on Beauty. The performance peaks at $\tau_{\text{int}}=5$ and degrades at both ends, as an overly sharp distribution narrows the supervision to a few items nearest each intent, while an overly smooth one dilutes the distinction among the items an intent describes. Figure~\ref{fig:hparam_tau_mix} shows that IntReg remains above LLM2X across the entire range of $\tau_{\text{mix}}$, which controls the sharpness of the intent mixture weights, indicating that the benefit of intent-level guidance does not hinge on how sharply the mixture is concentrated. Finally, Figure~\ref{fig:hparam_lambda} shows the effect of the regularization scale $\lambda$, which controls the overall magnitude of the regularization weights $g(s)$. Performance saturates around $\lambda \in [1, 2.5]$, indicating that IntReg is robust to $\lambda$.
% \begin{figure}[t]\small
% \begin{subfigure}{\linewidth}
% \centering
% \begin{subfigure}{0.47\linewidth}
%     \centering
%     \includegraphics[width=\linewidth]{Figures/Fig_hparam_tauc_beauty.png}
% \end{subfigure}
% \hfill
% \begin{subfigure}{0.47\linewidth}
%     \centering
%     \includegraphics[width=\linewidth]{Figures/Fig_hparam_tauc_toys.png}
% \end{subfigure}
% \vspace{-1mm}
% \caption{Intent-conditioned distribution temperature ($\tau_c$)}
% \end{subfigure}

% \vspace{1mm}

% \begin{subfigure}{\linewidth}
% \centering
% \begin{subfigure}{0.47\linewidth}
%     \centering
%     \includegraphics[width=\linewidth]{Figures/Fig_hparam_taui_beauty.png}
% \end{subfigure}
% \hfill
% \begin{subfigure}{0.47\linewidth}
%     \centering
%     \includegraphics[width=\linewidth]{Figures/Fig_hparam_taui_beauty.png}
% \end{subfigure}
% \vspace{-1mm}
% \caption{Semantic distribution temperature ($\tau_i$)}
% \end{subfigure}

% \vspace{-2mm}

% \caption{Performance of IntReg over varying temperature of intent-conditioned item distribution $\tau_c$, (b) temperature of semantic distribution $\tau_i$.}\label{fig:hyperparameter}
% \vspace{-3mm}
% \end{figure}


\subsection{Case Study}
\begin{figure}[t]
\centering
\includegraphics[width=\columnwidth]{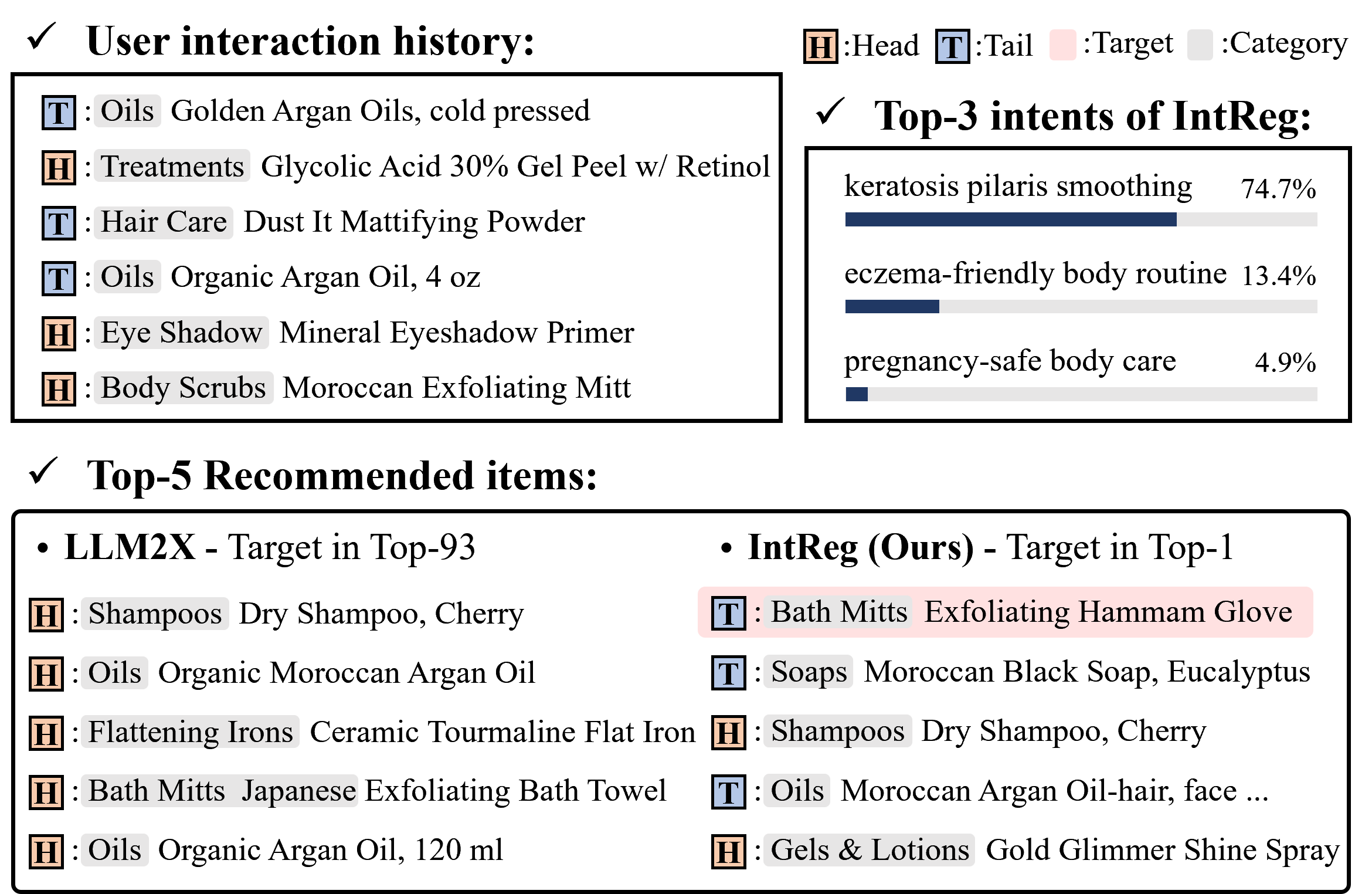}
% \vspace{-3mm}
\caption{Case study comparing the top-5 recommendations of LLM2X and IntReg for a Beauty sequence with SASRec. H and T denote head and tail items, respectively, and the highlighted item denotes the ground-truth item.}
\label{fig:case}
% \vspace{-3mm}
\end{figure}

IntReg's natural-language intents provide an interpretable view of the underlying purposes of a sequence. Figure~\ref{fig:case} provides a qualitative comparison of LLM2X and IntReg on a representative sequence from Beauty. The interaction history is highly heterogeneous, spanning categories such as oils, treatments, hair care, eye shadow, and body scrubs. Despite this categorical diversity, several interactions reflect a coherent underlying purpose, combining chemical and physical exfoliation with complementary skin care. This pattern is reflected in IntReg's intent mixture: \textit{`keratosis pilaris smoothing'} dominates with 74.7\%, followed by \textit{`eczema-friendly body routine'} (13.4\%) and \textit{`pregnancy-safe body care'} (4.9\%). Rather than assigning the sequence to a single intent, the mixture captures a dominant exfoliation-related purpose while retaining smaller contributions from alternative body-care intents. Inferring the ground-truth item from such a heterogeneous sequence is challenging, particularly because the target, \textit{`Exfoliating Hammam Glove'}, appears only once in the training data and thus provides little collaborative evidence. Nevertheless, its semantic connection to the immediately preceding \textit{`Moroccan Exfoliating Mitt'} is clear, as both serve the same exfoliation-related purpose. Notably, LLM2X is able to identify the relevant \textit{`Bath Mitts'} category, ranking a popular exfoliating bath towel fourth, yet places the actual target only at rank 93. Its top-5 recommendations are all head items and include less contextually relevant products such as a flat iron. In contrast, IntReg ranks the tail ground-truth item first and retrieves additional items consistent with the exfoliation-related context. This example highlights that the benefit of intent-level guidance goes beyond identifying a relevant product category: it helps distinguish a semantically appropriate but behaviorally sparse item from popular alternatives when collaborative evidence is limited.

% compares the recommendations of LLM2X and IntReg for a representative Beauty sequence. The history spans various categories, including oils, treatments, body scrubs, and eye shadow. What connects these items is not a category but a shared purpose: chemical exfoliation, physical exfoliation, and complementary moisturizing all appear in the same sequence. IntReg captures this cross-category relation through the intent \textit{keratosis pilaris smoothing}, which receives the largest mixture weight. The target item, \textit{Bath Mitts Exfoliating Hammam Glove}, is particularly challenging because it appears only once in the training data, despite being semantically close to the immediately preceding Moroccan exfoliating mitt. Interestingly, both models reach the relevant product category but differ in which item they prioritize.  LLM2X also surfaces \textit{Bath Mitts} at rank four, but selects the popular item in that category rather than the ground truth. IntReg instead ranks the tail ground-truth item first, and its recommendations remain within the exfoliation context rather than drifting to popular but unrelated products such as flat irons. This case illustrates that intent-level guidance can distinguish a sparse but contextually appropriate item where behavioral evidence alone favors popular alternatives.

\section{Conclusion}\label{sec:conclusion}

In this paper, we identified two key limitations of existing LLM-as-Extractor models: LLM representations serve only as initialization, and their semantic knowledge is exploited only at the level of individual items. To address these, we proposed \emph{\textbf{Int}ent-guided semantic \textbf{Reg}ularization (\textbf{IntReg})}, which maintains two complementary views of a user sequence: a collaborative view that learns sequential patterns from interactions, and a semantic view that provides higher-level guidance through natural-language intents. IntReg regularizes the former toward the latter, preserving LLM semantics as a persistent training signal while adaptively controlling the strength of guidance for each sequence. Extensive experiments on four real-world datasets demonstrated that IntReg consistently outperforms existing LLM-as-Extractor models across multiple SR backbones, with particularly strong gains on tail items. These findings highlight the value of leveraging LLM knowledge beyond item-wise initialization, providing persistent and higher-level guidance throughout behavior-driven collaborative learning.
\begin{acks}
    This work was supported by Hankuk University of Foreign Studies Research Fund (of 2026) and Institute of Information \& communications Technology Planning \& evaluation (IITP) grant and National Research Foundation of Korea (NRF) grant funded by the Korea government (MSIT) (No. 2710099195, RS-2019-II190421, RS-2027-00437633, RS-2027-25528384).
\end{acks}

\newpage
\section*{Ethics Statement}
This work aims to improve sequential recommendation by leveraging LLM-derived semantics and natural-language user intents, with particular benefits for long-tail items. IntReg is evaluated on publicly available benchmark datasets and introduces no additional data collection. However, semantic guidance derived from the frozen LLM and LLM-generated intent pool may reflect social or cultural biases encoded in the language model. The use of interaction histories also entails privacy considerations common to recommender systems. These risks can be mitigated by inspecting the natural-language intent pool before training and periodically evaluating recommendations for potential bias or harmful outcomes.

\bibliographystyle{ACM-Reference-Format}
\bibliography{references}

\end{document}